\documentclass[journal]{IEEEtran}
\usepackage{amsmath,amssymb,amsthm,mathtools,bm}
\usepackage{booktabs,tabularx,array,multirow}
\usepackage{graphicx}
\usepackage{enumitem}
\usepackage{hyperref}
\usepackage{xcolor}
\usepackage{microtype}
\renewcommand{\boxed}[1]{#1}
\hypersetup{colorlinks=true,linkcolor=blue,citecolor=blue,urlcolor=blue}
\numberwithin{equation}{section}
\newtheorem{theorem}{Theorem}[section]
\newtheorem{proposition}[theorem]{Proposition}
\newtheorem{lemma}[theorem]{Lemma}
\newtheorem{corollary}[theorem]{Corollary}
\theoremstyle{remark}
\newtheorem{remark}[theorem]{Remark}
\newcommand{\R}{\mathbb{R}}
\newcommand{\Pp}{\mathbb{P}}

\newcommand{\1}{\mathbf{1}}
\newcommand{\cR}{\mathcal{R}}
\newcommand{\cG}{\mathcal{G}}

\makeatletter
\newcommand\blfootnote[1]{%
  \begingroup
  \renewcommand\thefootnote{}%
  \long\def\@makefntext##1{\noindent ##1}%
  \footnotetext{#1}%
  \addtocounter{footnote}{-1}%
  \endgroup
}
\makeatother

\title{Finite-Alphabet Action-Risk Design for Semantic Communication under Packet Erasures}
\author{Tian Zhang, \emph{Member, IEEE}, and Zhirong Su}
\begin{document}
\maketitle
\blfootnote{%
T. Zhang and Z. Su are with Shandong Management University, Jinan 250357, China. He was also with Tsinghua University,
Beijing 100084, China, during this work. \\
Emails:\texttt{~tianzhang@sdnu.edu.cn, suzhirong007@163.com}%
}
\begin{abstract}
Semantic communication for control is ultimately judged by the physical action applied after decoding and fallback. We develop a source-conditioned excess-drift matrix that assigns a one-step Lyapunov cost to each source--action pair and scores finite-alphabet encoder--decoder paths before packet outcomes, state realizations, or plant noise are observed. Under a prescribed source-conditioned state law, this score equals the expected one-step excess drift. The finite-blocklength analysis characterizes the fidelity--risk region under packet erasures and decomposes it exactly over the four decoder outcomes. In an independent validation with 40 seed/codebook clusters, predicted pair risk closely tracks realized one-step physical excess drift. Comparisons with Hamming-only and flat selection quantify the associated risk--distortion tradeoff. The analysis also gives finite-action geometric separation, a finite-horizon persistence identity, and stopped local-regret bounds on a certified region. For continuous excess-drift costs, an exact conditional-mean sensitivity identity yields a positive lower bound under prescribed mean shifts, which are also examined in a selector stress test. A closed-loop audit measures how often the geometric conditions persist after initialization. Finally, a $K$-class non-identifiability result and a fixed-codebook finite-sample coupling bound characterize limits of semantic success as a proxy for physical risk. Code and reproducibility materials are available at \url{https://github.com/T98764321/finite-alphabet-action-risk}.
\end{abstract}


\section{Introduction}
\label{sec:introduction}

In a control loop, communication matters insofar as the decoded information leads to an appropriate physical action. A semantically plausible label or a low-distortion reconstruction can still induce an action that moves the state in an undesirable direction. This issue arises in networked robotics, remote actuation, and autonomous systems, where communication decisions feed directly into actuation. We therefore evaluate the path from the transmitted representation to the applied action and the resulting state transition.

Semantic and task-oriented communication choose representations according to downstream objectives rather than bitwise fidelity. Recent surveys describe semantic representations and communication architectures, while rate--distortion analyses formalize task-dependent fidelity criteria \cite{LuEtAl2024,GetuEtAl2024,StavrouKountouris2023}. Related control studies address semantic and logical co-design for mixed logical dynamical systems \cite{GirgisEtAl2024}, semantic multi-packet transmission with stability and $H_\infty$ guarantees \cite{YangEtAl2025}, and closed-loop sensing--communication--control with separate observation, estimation, and control objectives \cite{PanEtAl2025}. This paper investigates how the decoder and fallback protocol translate semantic decisions into physical actions. It also characterizes the conditions under which different action errors induce distinguishable state transitions.

The source-conditioned excess-drift matrix makes this distinction explicit. Its $(s,j)$ entry is the expected one-step Lyapunov increment under applied action $j$ minus that under the correct action, with both expectations taken under the prescribed state law conditional on source class $s$. Unlike Hamming distortion, it distinguishes symbolic errors with different physical consequences. Given a public finite codebook and the packet-erasure law, the matrix assigns each candidate path a score before channel outcomes, state realizations, or plant noise are observed. We establish the corresponding expectation identity and characterize the finite-blocklength fidelity--risk region. Independent-seed validation compares the predicted score with realized one-step excess drift and evaluates path selection against Hamming-only and flat coding. An exact conditional-mean identity, together with a separate mean-shift experiment, quantifies sensitivity to changes in the state law.

The Lyapunov event separates ordinary errors from exceptional external-to-center errors. Under the strict deterministic margins, the two events coincide in the noiseless model. If $\eta$ denotes the exceptional fraction among semantic/action errors, the conditional coupling is $q=\mathbb P(E_L\mid E_S)=1-\eta$. For every $K\geq3$, any $q\in[0,1]$ is attainable at each feasible semantic success probability in $[1/K,1)$. The analysis also gives the exact deterministic reachability threshold on the unrestricted state space, a finite-blocklength Fano rate--error bound, and a fixed-codebook conditional coupling identity. At the principal operating point, the Fano bound is structurally informative but numerically loose.

The attainable distortion--risk pairs form a finite set of protocol outcomes. Randomization fills their convex hull, but a linear scalarization always has a deterministic optimizer. Under independent packet erasures, each pair decomposes exactly across the four decoder outcomes. Varying Base-packet loss traces an affine segment in the fidelity--risk plane, along which fidelity and risk need not move in the same direction. Finite-horizon LQR evaluations and a costate decomposition then assess the corresponding trajectory-level effects.

A separate geometric analysis determines when an action error produces a distinct state transition and establishes finite-horizon persistence and stopped-regret bounds on a certified region. Together with the semantic-risk results, it clarifies both what the action-risk criterion can identify and where its guarantees apply. Section~\ref{sec:separation} develops the geometric results, Section~\ref{sec:semantic-risk} analyzes the relation between semantic errors and Lyapunov events, and Sections~\ref{sec:operational}--\ref{sec:results} formulate and evaluate the packetized design.
\section{Related Work}
\label{sec:related-work}

\subsection{Semantic and task-oriented communication}

Semantic and goal-oriented communication replace exact bitwise recovery with objectives tied to task performance. Surveys by Lu et al. and Getu et al. cover semantic representations, communication architectures, and applications, while Stavrou and Kountouris formulate context-dependent fidelity through rate--distortion theory. Broader reviews discuss the theory and applications of semantic and goal-oriented communication \cite{LuEtAl2024,GetuEtAl2024,StavrouKountouris2023,DoEtAl2026,FengEtAl2026}. These formulations assess whether the received representation preserves task-relevant information. In a feedback system, however, reconstruction fidelity alone does not determine the physical consequence of a decoding error. The same source-class error can lead to different applied actions depending on the decoder, the current state, and the fallback rule. In this paper, semantic errors are evaluated through their effects on physical actions rather than reconstruction fidelity alone. The source-conditioned excess-drift matrix assigns a one-step Lyapunov cost to each source--action pair, thereby distinguishing symbolic errors with different control consequences.

\subsection{Semantic communication and control}

Existing studies connect semantic communication to control through several complementary models. Girgis et al. use Koopman autoencoders for semantic and logical co-design in mixed logical dynamical systems with signal-temporal-logic specifications, with later work extending the framework to distinct systems \cite{GirgisEtAl2024,GirgisEtAl2026}. Yang et al. derive asymptotic-stability and $H_\infty$ conditions for semantic multi-packet transmission under their semantic-error model \cite{YangEtAl2025}, while their work on semantic-driven try-once-discard scheduling establishes input-to-state stability \cite{YangEtAl2025TCyb}. Tang et al. combine drift-plus-penalty and Lyapunov analysis for decentralized semantic communication and cooperative UAV tracking over unreliable MIMO channels \cite{TangEtAl2026}. Pan et al. distinguish observation-reconstruction, state-estimation, and control-level objectives in rate-limited closed-loop sensing and control \cite{PanEtAl2025}, and Wang et al. study semantic multi-packet networked control with aperiodic sampling and time-varying delays \cite{WangEtAl2027}. Those works address system-level co-design, stability, scheduling, or control objectives. The focus of this paper is the mapping from a source class and a decoder or fallback output to the physical action applied to the plant. Each possible outcome is assigned its own one-step Lyapunov cost, so that action errors with different control consequences can be distinguished.

\subsection{Quantized and packetized networked control}

Finite-level actuation and packet loss are established topics in networked control. Ishido et al. analyze packet dropouts together with finite-level quantization and derive stability conditions for their combined communication constraints \cite{IshidoEtAl2011}. Unlike conventional quantized-control formulations, the finite alphabet considered in this paper indexes semantic source classes rather than quantization levels of the plant state or control input. The receiver maps each decoded class to a physical action and applies a prescribed fallback action when packets are erased. Candidate paths are evaluated by their packet-outcome-weighted source--applied-action excess-drift costs.

\subsection{Information-theoretic formulation}

Information-theoretic limits on feedback and control have a long history \cite{TouchetteLloyd2000,TouchetteLloyd2004}. The finite-blocklength Fano inequality bounds the probability of four-ary action-estimation error in terms of the information carried by received packets \cite{Fano1961,CoverThomas2006}. That probability bound does not distinguish errors with different physical consequences. The formulation developed in this paper combines the finite-blocklength Fano bound with source-conditioned control costs. The Fano bound constrains the probability of action-estimation errors, whereas the source-conditioned matrix quantifies the one-step Lyapunov consequence of each source--action pair. This combination distinguishes errors by their physical effects rather than treating all action-estimation errors equally. The packetized model also distinguishes the fixed offered index-bit rate from the expected received index-bit rate, which accounts for packet erasures.

\section{Control-Theoretic Action Separation}
\label{sec:separation}

\subsection{Quadratic control model and transformed coordinates}
We consider a three-dimensional state $x\in\R^3$ and the parameterized quadratic Lyapunov function
\begin{equation}
 V_H(x)=\frac12 x^\top Hx,\qquad H\succ0.
 \label{eq:Vx}
\end{equation}
For the action-separation construction, assume that $H$ has simple spectrum, with ordered eigenvalues $0<\lambda_1<\lambda_2<\lambda_3$ and corresponding orthonormal eigenvectors $v_1,v_2,v_3$. Introduce the energy-normalizing coordinate and the associated transformed contraction matrix
\begin{equation}
 y=H^{1/2}x,
 \qquad B(H)=I-\frac12H^{-1/2}.
 \label{eq:transform}
\end{equation}
Then $V_H(x)=\frac12\|y\|_2^2$. In transformed coordinates we write $V(y)=\frac12\|y\|_2^2$. We use the deterministic transformed-state update
\begin{equation}
 y^+=q_j-B(H)y,
 \label{eq:update}
\end{equation}
where $j\in\{0,1,2,3\}$ is the action label ultimately decoded and applied, and $q_j=H^{1/2}u_j$ is the transformed action. The construction sets $q_0=0$ and $q_i=B(H)y_i$ for $i=1,2,3$.

Fix geometric parameters $r>0$, $\delta>0$, and $\rho>0$. Define the three unit directions and external centers by
\begin{align}
 w_1&=v_3,\\
 w_2&=-\frac12v_3+\frac{\sqrt3}{2}v_2,\\
 w_3&=-\frac12v_3-\frac{\sqrt3}{2}v_2,\\
 y_i&=rw_i,\quad i=1,2,3.
 \label{eq:centers}
\end{align}
The four semantic regions are
\begin{align}
 \cR_0&=\{y:\|y\|_2\leq\rho\},\\
 \cR_i&=\{y:\|y-y_i\|_2\leq\delta,\ \|y\|_2\leq r\},\quad i=1,2,3.
 \label{eq:regions}
\end{align}
The semantic label $i$ identifies the region containing the state, whereas $j$ denotes the action ultimately applied after decoding and fallback. A decoded reconstruction and the resulting physical action are therefore distinct objects.

The numerical witness used throughout the experiments is
\begin{equation}
\begin{aligned}
 H_0&=\begin{bmatrix}3&1.2&0.6\\1.2&2&0.7\\0.6&0.7&1\end{bmatrix},\\
 (r_0,\delta_0,\rho_0)&=(\sqrt{1.52},0.01,0.02).
\end{aligned}
 \label{eq:nominal-H}
\end{equation}
For this witness,
\begin{align*}
 (\lambda_1,\lambda_2,\lambda_3)&\approx(0.63958239,1.30109751,4.05932009),\\
 (\beta_1,\beta_2,\beta_3)&\approx(0.37479599,0.56165599,0.75183339),\\
 b(H_0)&=\|B(H_0)\|_2\approx0.7518333861.
\end{align*}
For the original three-direction construction, the explicit spectral formulas give, at $H_0$,
$c_0(H_0)\approx0.6147409571$ and
$c_1(H_0)\approx0.9728167025$. The three wrong-action lower-bound terms are approximately
$0.7428668851$, $0.7503852189$, and $1.1918506468$, respectively. These are floating-point numerical evaluations of the nominal witness, not interval-arithmetic certificates.

\subsection{Deterministic terminal capture separation}
The separation argument can be stated for a general linear map and a finite set of action directions. Let $B\in\mathbb R^{d\times d}$ and let $W=\{w_1,\ldots,w_m\}\subset\mathbb R^d$ consist of at least two distinct unit vectors. Define
\begin{equation}
\begin{aligned}
 b&=\|B\|_2,\qquad
 \sigma_0=\min_{1\leq i\leq m}\|Bw_i\|_2,\\
 \sigma_1&=\min_{i\ne j}\|B(w_j-w_i)\|_2,\qquad
 d_{\min}=\min_{i\ne j}\|w_j-w_i\|_2.
\end{aligned}
 \label{eq:general-separation-constants}
\end{equation}
For $r,\delta,\rho>0$, set $y_i=rw_i$, $q_0=0$, and $q_i=By_i$, with update $y^+=q_j-By$. The semantic regions are
\begin{align}
 \cR_0&=\{y:\|y\|_2\leq\rho\},\\
 \cR_i&=\{y:\|y-rw_i\|_2\leq\delta,\ \|y\|_2\leq r\},
 \quad i=1,\ldots,m.
 \label{eq:general-regions}
\end{align}
The nominal construction in \eqref{eq:centers}--\eqref{eq:regions} is recovered by taking $d=3$, $m=3$, $B=B(H)$, and the three displayed directions. For that construction, the constants in \eqref{eq:general-separation-constants} are exactly $b(H)$, $c_0(H)$, and $c_1(H)$, while $d_{\min}=\sqrt3$.

Define the correct-action radius and wrong-action lower bound by
\begin{align}
 a_{\rm cor}(B)&=b\max\{\rho,\delta\},\label{eq:correct-center}\\
 m_{\rm err}(B)&=\min\{r\sigma_0-b\rho,\ r\sigma_0-b\delta,\ r\sigma_1-b\delta\}.
 \label{eq:wrong-bound}
\end{align}
The terminal separation margin is $c_{\rm sep}(B)=m_{\rm err}(B)-\rho$.

\begin{proposition}[General linear action separation]
\label{prop:separation}
Let $B\in\mathbb R^{d\times d}$ and let $W$ be a finite set of distinct unit vectors, with regions and actions as specified in the construction preceding this proposition. Suppose
\begin{align}
 b&<1, & b\delta&<\rho,\label{eq:sep-cond-correct}\\
 r-\delta&>\rho, & rd_{\min}&>2\delta,\label{eq:sep-cond-disjoint}\\
 r\sigma_0-b\rho&>\rho,\nonumber\\
 r\sigma_0-b\delta&>\rho,\nonumber\\
 r\sigma_1-b\delta&>\rho.\label{eq:sep-cond-wrong}
\end{align}
Then the $m+1$ semantic regions are pairwise disjoint, every correct action maps its region strictly into $\cR_0$, and every incorrect action maps its region strictly outside $\cR_0$. In particular,
\begin{equation}
 \boxed{\1\{y^+\notin\cR_0\}=\1\{j\ne i\}.}
 \label{eq:indicator-equivalence}
\end{equation}
Consequently, for any distribution supported on these semantic regions, $p_C=D$, where $p_C=\Pp(y^+\notin\cR_0)$ and $D=\Pp(j\ne i)$. The strict conditions define an open feasible set in the product of the matrix, direction, and positive geometric-parameter domains.
\end{proposition}

\begin{proof}
The distance from the center of $\cR_0$ to each external center is $r$, and the distance between distinct external centers is at least $rd_{\min}$. Thus \eqref{eq:sep-cond-disjoint} makes the regions pairwise disjoint.

For a correct center action, $y^+=-By$, so $\|y^+\|_2\leq b\rho<\rho$. For a correct external action, writing $y=rw_i+e$ with $\|e\|_2\leq\delta$ gives $y^+=-Be$ and $\|y^+\|_2\leq b\delta<\rho$.

For an incorrect action there are three cases. If $i=0$ and $j\ne0$, then
\[
 \|y^+\|_2=\|B(rw_j-y)\|_2
 \geq r\|Bw_j\|_2-b\rho
 \geq r\sigma_0-b\rho>\rho.
\]
If $i\ne0$ and $j=0$, write $y=rw_i+e$, where $\|e\|_2\leq\delta$. Then
\[
 \|y^+\|_2=\|By\|_2
 \geq r\|Bw_i\|_2-b\delta
 \geq r\sigma_0-b\delta>\rho.
\]
Finally, if $i,j\ne0$ and $i\ne j$, then
\[
\begin{aligned}
 \|y^+\|_2&=\|B(rw_j-y)\|_2\\
 &\geq r\|B(w_j-w_i)\|_2-b\delta\\
 &\geq r\sigma_1-b\delta>\rho.
\end{aligned}
\]
These cases prove the indicator identity, and taking expectations gives $p_C=D$. Openness follows because the operator norm, the finite minima defining $\sigma_0$, $\sigma_1$, and $d_{\min}$, and all expressions in the strict inequalities are continuous in $(B,W,r,\rho,\delta)$ on the domain of distinct unit directions. The nominal construction satisfies the conditions by the numerical margins at the nominal witness, so the general feasible set is nonempty.
\end{proof}

\begin{proposition}[Quantitative robustness of finite-action separation]
\label{prop:separation-perturbation}
Assume the hypotheses of Proposition~\ref{prop:separation} for fixed $W,r,\rho,\delta$, and define the positive strict margins
\begin{align*}
\mu_0&=1-b, &\mu_1&=\rho-b\delta,\\
\mu_2&=r\sigma_0-b\rho-\rho,\\
\mu_3&=r\sigma_0-b\delta-\rho,\\
\mu_4&=r\sigma_1-b\delta-\rho.
\end{align*}
Set
\[
\varepsilon_* =\min\left\{\mu_0,\frac{\mu_1}{\delta},
\frac{\mu_2}{r+\rho},\frac{\mu_3}{r+\delta},
\frac{\mu_4}{2r+\delta}\right\}.
\]
Then every matrix $\widetilde B$ satisfying
\[
\|\widetilde B-B\|_2<\varepsilon_*
\]
also satisfies all the conditions of Proposition~\ref{prop:separation}. Hence the correct-action/incorrect-action capture identity remains valid throughout this explicit spectral-norm neighborhood of $B$.
\end{proposition}

\begin{proof}
Write $\varepsilon=\|\widetilde B-B\|_2$. The operator norm obeys $\widetilde b\leq b+\varepsilon$. For every unit vector $w$, $\|\widetilde Bw\|_2\geq\|Bw\|_2-\varepsilon$, and for every pair of unit vectors $w_i,w_j$,
\[
\|\widetilde B(w_j-w_i)\|_2\geq
\|B(w_j-w_i)\|_2-2\varepsilon.
\]
Consequently $\widetilde\sigma_0\geq\sigma_0-\varepsilon$ and $\widetilde\sigma_1\geq\sigma_1-2\varepsilon$. The five terms in the definition of $\varepsilon_*$ respectively preserve $\widetilde b<1$, $\widetilde b\delta<\rho$, and the three strict wrong-action inequalities. The region-disjointness conditions do not depend on $B$. Proposition~\ref{prop:separation} therefore applies to $\widetilde B$.
\end{proof}

The proposition separates the geometric mechanism from the particular formula used to construct $B$. In particular, none of its sufficient conditions requires $B$ to have the form $I-\tfrac12H^{-1/2}$. That formula is used only to produce and numerically certify one nonempty instance. Two elementary invariances make this distinction explicit. If $U$ is orthogonal, replacing $(B,W)$ by $(UBU^\top,UW)$ leaves $b$, $\sigma_0$, $\sigma_1$, and $d_{\min}$ unchanged. If $(r,\delta,\rho)$ is feasible, then $(ar,a\delta,a\rho)$ is feasible for every $a>0$, since all geometric margins scale by $a$ while the contraction condition $b<1$ is unchanged. What remains model-specific is whether a given control system supplies a map and action directions satisfying the inequalities. The $60$-degree quadratic construction provides one explicit, numerically certified instance.

For this construction, the constants have the explicit spectral expressions
\begin{align}
 c_0(H)&=\min\left\{|\beta_3|,\sqrt{\tfrac14\beta_3^2+\tfrac34\beta_2^2}\right\},\\
 c_1(H)&=\min\left\{\sqrt{\tfrac94\beta_3^2+\tfrac34\beta_2^2},\sqrt3|\beta_2|\right\},
 \label{eq:c0-c1}
\end{align}
where $\beta_k=1-(2\sqrt{\lambda_k(H)})^{-1}$. At the nominal witness,
\[
 c_0(H_0)\approx0.6147409571,\qquad
 c_1(H_0)\approx0.9728167025.
\]
The three wrong-action lower-bound terms are approximately $0.7428668851$, $0.7503852189$, and $1.1918506468$. These nominal values are floating-point evaluations. The uniform parameter-box certificate in Proposition~\ref{prop:separation-parameter-box} is obtained independently from rational eigenvalue brackets and conservative spectral bounds.

\begin{proposition}[Certified parameter box for action separation]
\label{prop:separation-parameter-box}
Let $H_0$ be the matrix in \eqref{eq:nominal-H}, let $r_0=\sqrt{1.52}$, and construct the three directions from the ordered eigenvectors of the symmetric matrix $H$ as in \eqref{eq:centers}. Suppose
\begin{equation}
\begin{aligned}
 \|H-H_0\|_2&\leq0.01,\qquad
 r\in[r_0-0.01,r_0+0.01],\\
 \delta&\in[0.009,0.011],\qquad
 \rho\in[0.018,0.022].
\end{aligned}
 \label{eq:separation-certified-box}
\end{equation}
Then $H$ is positive definite with simple spectrum, and every condition in Proposition~\ref{prop:separation} holds. In particular, the action-capture identity \eqref{eq:indicator-equivalence} is uniform over this entire four-parameter family.
\end{proposition}

\begin{proof}
The characteristic polynomial of $H_0$ is
\[
 500\lambda^3-3000\lambda^2+4355\lambda-1689.
\]
Its three roots lie, respectively, in $(0.63958,0.63959)$, $(1.30109,1.30111)$, and $(4.05931,4.05933)$. Direct substitution gives the sign changes $P(0.63958)<0<P(0.63959)$, $P(1.30109)>0>P(1.30111)$, and $P(4.05931)<0<P(4.05933)$, where $P$ denotes this polynomial. Weyl's eigenvalue inequality \cite{HornJohnson2013} therefore gives, throughout \eqref{eq:separation-certified-box},
\[
\begin{aligned}
 0.62958&<\lambda_1(H)<0.64959,\\
 1.29109&<\lambda_2(H)<1.31111,\\
 4.04931&<\lambda_3(H)<4.06933.
\end{aligned}
\]
The intervals are disjoint and positive, so $H$ remains positive definite with simple spectrum. Since all three eigenvalues exceed $1/4$, the spectral values
\[
 \beta_k=1-\frac{1}{2\sqrt{\lambda_k(H)}}
\]
are positive and increasing with $k$, and $b=\|B(H)\|_2=\beta_3$. The explicit formulas for $c_0(H)=\sigma_0$ and $c_1(H)=\sigma_1$ then give the conservative bounds
\[
 b\leq0.752139,\qquad
 \sigma_0\geq0.613485,\qquad
 \sigma_1\geq0.969879.
\]
For the three directions, $d_{\min}=\sqrt3$. Combining these bounds with the endpoints in \eqref{eq:separation-certified-box} yields
\begin{align*}
 1-b&\geq0.247861, & \rho-b\delta&\geq0.00972,\\
 r-\delta-\rho&\geq1.18988, & r\sqrt3-2\delta&\geq2.09609,\\
 r\sigma_0-b\rho-\rho&\geq0.71167, &
 r\sigma_0-b\delta-\rho&\geq0.71994,\\
 r\sigma_1-b\delta-\rho&\geq1.15577.
\end{align*}
Every lower bound is strictly positive. These are precisely the contraction, correct-action, region-disjointness, and wrong-action margins required by Proposition~\ref{prop:separation}. The proposition therefore applies uniformly throughout the stated parameter box.
\end{proof}

The certified box is a local guarantee, not a description of the full feasible set. To test whether feasibility is confined to a neighborhood of the selected witness, we drew non-witness symmetric matrices on larger spectral-norm shells. For each radius $R$, we generated 20,000 independent matrices of the form
\[
 H=H_0+R\frac{A}{\|A\|_2},\qquad A=\frac{G+G^\top}{2},
\]
where the entries of $G$ are independent standard normal variables. For each draw, the three directions were recomputed from the ordered eigenvectors of $H$, while $r=r_0$, $\delta=0.01$, and $\rho=0.02$ were held fixed. We tested positive definiteness, simple spectrum, all action-separation inequalities in Proposition~\ref{prop:separation}, and all four Lyapunov margins in Proposition~\ref{prop:lyapunov-alignment}.

\begin{table}[t]
\centering\setlength{\tabcolsep}{2.5pt}\footnotesize
\caption{Random-direction shell audit of the $H$-dependent geometric conditions. Each shell contains 20,000 symmetric perturbations.}
\label{tab:H-family-shell-audit}
\begin{tabularx}{\columnwidth}{r>{\centering\arraybackslash}X>{\centering\arraybackslash}X>{\centering\arraybackslash}X}
\toprule
$R$ & \shortstack{Separation\\feasible} & \shortstack{Separation and\\Lyapunov alignment\\feasible} & \shortstack{Lyapunov alignment\\given separation}\\
\midrule
0.01 & 100.00\% & 100.00\% & 100.00\%\\
0.05 & 100.00\% & 100.00\% & 100.00\%\\
0.10 & 100.00\% & 89.15\% & 89.15\%\\
0.25 & 100.00\% & 71.17\% & 71.17\%\\
0.50 & 100.00\% & 66.03\% & 66.03\%\\
1.00 & 74.82\% & 54.10\% & 72.31\%\\
1.50 & 50.28\% & 42.08\% & 83.70\%\\
\bottomrule
\end{tabularx}
\end{table}

The action-separation conditions held for every sampled matrix through $R=0.5$, fifty times the radius of the certified $H$-box. At $R=1.0$ and $R=1.5$, respectively 74.82\% and 50.28\% of all draws remained separation-feasible. The rejected separation draws at these two radii were dominated by loss of positive definiteness or failure of the contraction condition $b<1$. Only two of the 20,000 draws at $R=1.5$ failed one of the remaining geometric margins. Lyapunov alignment is more restrictive. Its limiting condition in the intermediate shells was almost always $\gamma_{\mathrm{ext}\to\mathrm{ext}}>0$. At $R=0.5$, for example, separation held in all draws but the full set of Lyapunov margins held in 66.03\%. At $R=1.5$, 42.08\% of all draws satisfied both sets of conditions. These are acceptance rates under the stated shell-sampling distribution, not volume fractions of spectral-norm balls or uniform guarantees over those balls. Under this sampling distribution, action separation remains feasible well beyond the certified 0.01 neighborhood, whereas Lyapunov alignment has a narrower feasible range.

\subsection{Additive-noise robustness}
Now consider
\begin{equation}
 \widetilde y^+=q_j-By+\xi.
 \label{eq:noisy-update}
\end{equation}
For the parameterized geometry, define the two-sided deterministic noise margin
\begin{equation}
 \varepsilon_*(B)=\min\{\rho-a_{\rm cor}(B),\ m_{\rm err}(B)-\rho\}>0.
 \label{eq:eps-star}
\end{equation}
If $\|\xi\|_2<\varepsilon_*(B)$, correct actions remain captured and incorrect actions remain outside $\cR_0$. For the nominal witness $H_0$, the first term is smaller and $\varepsilon_*(H_0)\approx0.0049633323$. For an arbitrary additive-noise distribution,
\begin{equation}
 \boxed{|p_C-D|\leq\Pp(\|\xi\|_2\geq\varepsilon_*(B)).}
 \label{eq:noise-bound}
\end{equation}
The bound in \eqref{eq:noise-bound} assumes that the pre-transition state is supported on the four semantic regions and that its region label is the label against which the applied action is judged. For a general process, write $\mathcal R=\bigcup_{i=0}^3\mathcal R_i$ and let $\iota(y)$ denote the unique region index when $y\in\mathcal R$. If $S$ is an exogenous task label, define
\begin{align*}
 \pi_{\rm out}&=\Pr(Y\notin\mathcal R),\\
 \pi_{\rm mis}&=\Pr(Y\in\mathcal R,\ S\ne\iota(Y)).
\end{align*}
In this notation, $p_C=\Pr(Y^+\notin\mathcal R_0)$ and $D=\Pr(J\ne S)$. On the event $\{Y\in\mathcal R,\ S=\iota(Y),\ \|\xi\|_2<\varepsilon_*(B)\}$, the deterministic separation argument gives the same indicator identity as in Proposition~\ref{prop:separation}. Therefore
\begin{equation}
 \boxed{\begin{aligned}
 |p_C-D|&\leq \pi_{\rm out}+\pi_{\rm mis}\\
 &\quad+\Pr\!\left(Y\in\mathcal R,\ S=\iota(Y),\right.\\
 &\qquad\qquad\left.\|\xi\|_2\geq\varepsilon_*(B)\right).
 \end{aligned}}
 \label{eq:offregion-noise-bound}
\end{equation}
The two additional terms measure loss of region support and disagreement between the exogenous task label and the state-region label. Neither is controlled by the additive-noise tail. The original bound \eqref{eq:noise-bound} is recovered when $\pi_{\rm out}=\pi_{\rm mis}=0$.

The restricted identity gives a one-step certificate when the current state lies in a certified region, the task/action label agrees with that region, and the transition disturbance remains within the certified margin. A receding-horizon controller can renew the certificate by checking region membership and label agreement at each decision epoch. When either check fails, the general bound \eqref{eq:offregion-noise-bound} accounts for the resulting loss of region support or label agreement.

For the nominal three-dimensional construction, if $\xi\sim\mathcal N(0,\sigma^2I_3)$, the right-hand side of \eqref{eq:noise-bound} is the three-dimensional chi/Maxwell tail
\begin{equation}
 \tau(\sigma)=\operatorname{erfc}\!\left(\frac{\varepsilon_*(B)}{\sqrt2\sigma}\right)
 +\sqrt{\frac2\pi}\frac{\varepsilon_*(B)}{\sigma}
 \exp\!\left(-\frac{\varepsilon_*(B)^2}{2\sigma^2}\right).
 \label{eq:maxwell-tail}
\end{equation}
For the nominal witness and the theoretical setting $\sigma=0.15$, interpreted as the per-coordinate standard deviation in $y$-coordinates, $\tau\approx0.99999037$, so the resulting probability bound is loose. The control experiments use $\sigma_y=0.005$ as a separate stress-test setting.

\begin{remark}[Noise-coordinate convention]
The covariance convention in \eqref{eq:maxwell-tail} is $\operatorname{Cov}(\xi)=\sigma^2I_3$ in transformed $y$-coordinates. A covariance specified in the original $x$-coordinates would transform as $H^{1/2}\Sigma_xH^{1/2}$ and need not be isotropic. Discrete transition parameters in the nested codebook are not physical state noise.
\end{remark}

\subsection{Finite-horizon geometric persistence and stopped regret}
\label{subsec:finite-horizon-stopped-regret}
The one-step identity in Proposition~\ref{prop:separation} compares the applied action with the region label at a single transition. A finite-horizon statement requires a stronger margin. A correct action must send every region into the central region, whereas an incorrect action must send the next state outside the entire region union. Write $c_0=0$, $c_i=y_i$ for $i=1,2,3$, $q_i=Bc_i$, and $s_0=\rho$, $s_i=\delta$. For the four-region construction, define
\begin{align}
 \mu_C&=\rho-\|B\|_2\max\{\rho,\delta\},\label{eq:mu-correct}\\
 \mu_G&=\min_{i\ne j,\ k\in\{0,1,2,3\}}
 \left\{\|B(c_j-c_i)-c_k\|_2-\|B\|_2s_i-s_k\right\},\label{eq:mu-global}\\
 \eta&=\min\{\mu_C,\mu_G\}.\label{eq:eta-global}
\end{align}
The minimum in $\mu_G$ ranges over every possible target region, not only the central region.

\begin{lemma}[One-step capture and global exclusion]
\label{lem:global-capture}
Suppose $\mu_C>0$ and $\mu_G>0$. If $y\in\cR_i$ and $\|\xi\|_2<\eta$, then the noisy update
\[
 y^+=q_j-By+\xi
\]
satisfies $y^+\in\cR_0$ when $j=i$, and $y^+\notin\cG:=\bigcup_{k=0}^3\cR_k$ when $j\ne i$.
\end{lemma}
\begin{proof}
For $j=i$, write $y=c_i+e$ with $\|e\|_2\leq s_i$. Since $q_i=Bc_i$, we have $y^+=-Be+\xi$, and hence
\[
 \|y^+\|_2\leq\|B\|_2s_i+\|\xi\|_2<\rho
\]
by the definition of $\mu_C$. For $j\ne i$, the distance to any target center $c_k$ obeys
\[
 \|y^+-c_k\|_2
 \geq\|B(c_j-c_i)-c_k\|_2-\|B\|_2s_i-\|\xi\|_2>s_k,
\]
where the last inequality follows from $\|\xi\|_2<\mu_G$. Thus the next state is outside every region.
\end{proof}

Let $S_0$ be an exogenous initial task label and assume $y_0\in\cR_{S_0}$. For a horizon $T\geq2$, define the persistence events
\begin{align}
 \mathsf E_T&=\{J_0=S_0,\ J_t=0\text{ for }1\leq t<T\},\label{eq:ET-persistence}\\
 \mathsf A_T&=\{y_t\in\cG\text{ for }0\leq t\leq T\}.\label{eq:AT-persistence}
\end{align}
Let $\xi_t$ be independent and identically distributed, with $\tau=\Pr(\|\xi_t\|_2\geq\eta)$. The source symbols after initialization may be exogenous and need not agree with the current geometric region label.

\begin{theorem}[Finite-horizon persistence equivalence]
\label{thm:finite-persistence}
Under the assumptions of Lemma~\ref{lem:global-capture} and the initial support condition $y_0\in\cR_{S_0}$, on the event
\[
 \max_{0\leq t<T}\|\xi_t\|_2<\eta,
\]
one has $\mathsf A_T$ if and only if $\mathsf E_T$. In particular,
\begin{equation}
 \left|\Pr(\mathsf A_T)-\Pr(\mathsf E_T)\right|\leq T\tau,
 \qquad
 \Pr(\mathsf A_T)\leq\Pr(\mathsf E_T)+T\tau.
 \label{eq:persistence-probability}
\end{equation}
\end{theorem}
\begin{proof}
On the noise-good event, Lemma~\ref{lem:global-capture} applies at every transition. At time zero, remaining in $\cG$ after the transition is equivalent to choosing $J_0=S_0$, and the resulting state lies in $\cR_0$. At every subsequent time, the current state is in $\cR_0$. Remaining in $\cG$ after the transition is then equivalent to choosing $J_t=0$, and the next state again lies in $\cR_0$. Induction gives the equivalence. The two indicators can differ only when at least one of the $T$ noise vectors violates the margin, whose probability is at most $T\tau$ by the union bound. This proves \eqref{eq:persistence-probability}.
\end{proof}

For the semantic converse, suppose $S_t$ are independent and uniform on $\{0,1,2,3\}$ for $1\leq t<T$, and define the expected applied-action distortion
\[
 D_T^{\rm act}=\frac1T\sum_{t=0}^{T-1}\Pr(J_t\ne S_t),
 \qquad K=\sum_{t=1}^{T-1}\1\{S_t\ne0\}.
\]
Then $K\sim\operatorname{Bin}(T-1,3/4)$, and on $\mathsf E_T$ the number of semantic errors over the horizon is exactly $K$. Let $F_K^{-1}$ denote the left-continuous quantile function of $K$ and define
\begin{equation}
 \begin{aligned}
 \Phi_{T-1}(p)&=\int_0^p F_K^{-1}(u)\,du,\\
 \bar p_T(D)&=\sup\{p\in[0,1]:\Phi_{T-1}(p)\leq TD\}.
 \end{aligned}
 \label{eq:semantic-envelope}
\end{equation}
Because $K$ is integer-valued, $\Phi_{T-1}$ is an explicitly computable piecewise-linear function.

\begin{proposition}[Semantic-distortion converse]
\label{prop:semantic-distortion-converse}
For every event $\mathsf E_T$ with probability $p=\Pr(\mathsf E_T)$,
\begin{equation}
 TD_T^{\rm act}\geq\Phi_{T-1}(p),
 \qquad
 \Pr(\mathsf E_T)\leq\bar p_T(D_T^{\rm act}).
 \label{eq:semantic-distortion-bound}
\end{equation}
\end{proposition}
\begin{proof}
The total number of semantic errors is nonnegative and equals $K$ on $\mathsf E_T$. Hence its expectation is at least $\mathbb E[K\1\{\mathsf E_T\}]$. Among all events of fixed probability $p$, this expectation is minimized by selecting the lowest values of $K$ first, with randomization only at a boundary atom. The resulting lower envelope is precisely the quantile integral $\Phi_{T-1}(p)$. Inverting this monotone piecewise-linear envelope gives the second inequality.
\end{proof}

The particular disjoint closed-loop codebook generator used in the corresponding experiment has an additional symmetry. Its random codebook law is invariant under a common permutation of the four symbols, the mutation mechanism is permutation-equivariant, and the fallback action is the fixed zero symbol. Let $C$ denote the realized codebook, and let $q_C$ be the conditional one-time probability that the applied action is zero. Conditional on $C$, the source and channel draws are independent over time. The symmetry of the ensemble makes the non-erasure output uniform after averaging over $C$, while an erasure invokes the zero fallback. Thus, for the applicable erasure probability $\epsilon$,
\begin{equation}
 \Pr(\mathsf E_T)\leq\mathbb E_C[q_C^{T-1}]
 \leq\mathbb E_C[q_C]
 =\epsilon+\frac{1-\epsilon}{4}.
 \label{eq:symmetry-persistence-bound}
\end{equation}
The first inequality drops the additional requirement $J_0=S_0$, and the second uses $q_C^{T-1}\leq q_C$ for $T\geq2$. Combining \eqref{eq:semantic-distortion-bound} and \eqref{eq:symmetry-persistence-bound} gives
\begin{equation}
 \Pr(\mathsf E_T)\leq p_T^\star(D_T^{\rm act},\epsilon)
 :=\min\left\{\bar p_T(D_T^{\rm act}),\epsilon+\frac{1-\epsilon}{4}\right\}.
 \label{eq:combined-persistence-bound}
\end{equation}
The symmetry term is specific to this ensemble and its fixed-zero fallback. It is not a bound for arbitrary codebooks or selectors.

We next convert the persistence converse into a stopped local-regret bound. Let
\[
 \tau_G=\inf\{t\geq0:y_t\notin\cG\},
\]
with $\tau_G=+\infty$ if the state never exits, and define the geometric-oracle one-step excess drift
\begin{equation}
 \Gamma(y,i,j)=\frac12\|q_j-By\|_2^2-\frac12\|q_i-By\|_2^2.
 \label{eq:geometric-oracle-regret}
\end{equation}
For $y=c_i+e\in\cR_i$, $\|e\|_2\leq s_i$, the difference satisfies
\[
 \Gamma(y,i,j)=\frac12\|q_j-q_i\|_2^2-(q_j-q_i)^\top Be.
\]
Consequently the uniform wrong-action margin
\begin{equation}
 \kappa=\min_{i\ne j}\left\{\frac12\|q_j-q_i\|_2^2
 -s_i\|B^\top(q_j-q_i)\|_2\right\}
 \label{eq:kappa-geometric}
\end{equation}
controls every incorrect action while the state is in $\cG$. Define
\[
 \mathcal R_T^G=\sum_{t=0}^{T-1}\1\{t<\tau_G\}
 \Gamma(y_t,\iota(y_t),J_t),
\]
where $\iota(y)$ is the unique region index for $y\in\cG$.

\begin{theorem}[Stopped geometric-oracle regret]
\label{thm:stopped-geometric-regret}
If $\kappa>0$, then
\begin{equation}
 \mathbb E[\mathcal R_T^G]\geq
 \kappa\left[1-p_T^\star(D_T^{\rm act},\epsilon)-T\tau\right]_+.
 \label{eq:stopped-geometric-bound}
\end{equation}
\end{theorem}
\begin{proof}
On the event $\mathsf A_T^c$ and the noise-good event, Theorem~\ref{thm:finite-persistence} implies $\mathsf E_T^c$. The first transition at which the trajectory leaves $\cG$ must therefore be caused by an incorrect action from a state in $\cG$. At that transition the summand in $\mathcal R_T^G$ is at least $\kappa$. Since $\Pr(\mathsf A_T^c)\geq1-\Pr(\mathsf E_T)-T\tau$, the expected stopped regret is at least $\kappa[1-\Pr(\mathsf E_T)-T\tau]_+$. Apply \eqref{eq:combined-persistence-bound}.
\end{proof}

For the quadratic LQR lookahead, define the conditional one-step action-energy plus next-state quadratic-cost difference
\begin{equation}
 \begin{aligned}
 \Gamma_H(y,i,j)&=\|q_j\|_2^2-\|q_i\|_2^2\\
 &\quad +(q_j-By)^\top H(q_j-By)\\
 &\quad -(q_i-By)^\top H(q_i-By).
 \end{aligned}
 \label{eq:lqr-lookahead-regret}
\end{equation}
The common zero-mean additive-noise covariance cancels in this difference. Writing $d_{ij}=q_j-q_i$ and $y=c_i+e$ gives
\begin{equation}
 \Gamma_H(y,i,j)=\|q_j\|_2^2-\|q_i\|_2^2
 +d_{ij}^\top Hd_{ij}-2d_{ij}^\top HBe.
 \label{eq:lqr-lookahead-expand}
\end{equation}
It follows that
\begin{equation}
 \kappa_H=\min_{i\ne j}\left\{
 \|q_j\|_2^2-\|q_i\|_2^2+d_{ij}^\top Hd_{ij}
 -2s_i\|B^\top Hd_{ij}\|_2\right\}
 \label{eq:kappa-lqr}
\end{equation}
is a uniform lower bound on $\Gamma_H$ for every wrong action in $\cG$. Defining $\mathcal R_{T,H}^G$ by replacing $\Gamma$ with $\Gamma_H$ in the stopped sum gives the bound stated in Theorem~\ref{thm:stopped-lqr-regret}.

\begin{theorem}[Stopped LQR-lookahead regret]
\label{thm:stopped-lqr-regret}
If $\kappa_H>0$, then
\begin{equation}
 \boxed{\mathbb E[\mathcal R_{T,H}^G]\geq
 \kappa_H\left[1-p_T^\star(D_T^{\rm act},\epsilon)-T\tau\right]_+.}
 \label{eq:stopped-lqr-bound}
\end{equation}
\end{theorem}
\begin{proof}
The proof of Theorem~\ref{thm:stopped-geometric-regret} uses only that every wrong action before exit contributes at least a fixed positive amount. Equation~\eqref{eq:lqr-lookahead-expand} and the definition of $\kappa_H$ provide that amount for $\Gamma_H$, so the same event argument applies.
\end{proof}

Both regret quantities accumulate only until the first exit from $\cG$. The LQR-lookahead term compares actions conditionally at a common current state. The resulting guarantees are stopped finite-horizon lower bounds based on conditional one-step action comparisons.

\begin{proposition}[Uniform parameter-box certificate for stopped regret]
\label{prop:stopped-regret-parameter-box}
Let $H_0$ be the matrix in \eqref{eq:nominal-H}, $r_0=\sqrt{1.52}$, and construct $w_i$ from the ordered eigenvectors of $H$ as in \eqref{eq:centers}. Suppose
\begin{equation}
 \begin{aligned}
 \|H-H_0\|_2&\leq0.01,\quad r\in[r_0-0.01,r_0+0.01],\\
 \delta&\in[0.009,0.011],\quad \rho\in[0.095,0.097].
 \end{aligned}
 \label{eq:stopped-regret-box}
\end{equation}
Then the four regions are pairwise disjoint. They also satisfy these strict uniform bounds.
\begin{equation}
 \begin{aligned}
 \|B\|_2&<0.75220,\quad \mu_C>0.0235,\\
 \mu_G&>0.2190,\quad \eta>0.0235,\quad \kappa_H>0.7130.
 \end{aligned}
 \label{eq:stopped-regret-uniform-margins}
\end{equation}
For isotropic Gaussian noise with $\sigma_y=0.005$ and $T=100$, the one-step tail obeys $\tau<0.0000656$, so $T\tau<0.00656$ uniformly over the box.
\end{proposition}
\begin{proof}
The exact characteristic polynomial of $H_0$ is
\[
 p(x)=x^3-6x^2+\frac{871}{100}x-\frac{1689}{500}.
\]
A rational Sturm sequence isolates its three simple positive roots in $(0.6395,0.6397)$, $(1.3010,1.3012)$, and $(4.059,4.060)$. The endpoint variation counts are $(3,2)$, $(2,1)$, and $(1,0)$, respectively. Weyl's inequality then gives the outward eigenvalue enclosures
\[
 \begin{aligned}
 \lambda_1(H)&\in[0.6295,0.6497],\\
 \lambda_2(H)&\in[1.291,1.312],\\
 \lambda_3(H)&\in[4.049,4.071].
 \end{aligned}
\]
Rational enclosures for the square roots, $\sqrt3$, the radius endpoints, and the spectral factors $1-(2\sqrt{\lambda_\ell})^{-1}$ are propagated through the explicit two-dimensional direction formulas. Exact rational interval arithmetic checks all twelve ordered wrong-action pairs in $\kappa_H$ and all forty-eight $(i,j,k)$ triples in $\mu_G$. The resulting conservative lower bounds are $\mu_C\geq0.023541$, $\mu_G\geq0.219066264$, and $\kappa_H\geq0.7131016350$, which imply \eqref{eq:stopped-regret-uniform-margins}. The regions are pairwise disjoint throughout the box. Finally, for $Z\sim\chi_3$,
\[
 \Pr(Z\geq x)\leq\sqrt{\frac2\pi}(x+x^{-1})e^{-x^2/2}.
\]
At $x\geq\eta/\sigma_y>4.7$, rational upper bounds give $\Pr(Z\geq x)<0.0000656$. The union bound over $T=100$ transitions gives the stated $T\tau$ bound.
\end{proof}

The interval certificate also yields parameter-uniform lower bounds for the stopped LQR-lookahead theorem. Writing $\theta=\epsilon+(1-\epsilon)/4$, the conservative right-hand side $0.7130[1-\theta-0.00656]$ is shown in Table~\ref{tab:uniform-lookahead-bounds}. These bounds are rounded downward.
\begin{table}[t]
\centering\small
\caption{Uniform lower bounds for stopped LQR-lookahead regret over the parameter box in Proposition~\ref{prop:stopped-regret-parameter-box}.}
\label{tab:uniform-lookahead-bounds}
\begin{tabular}{cc}
\toprule
$\theta$ & Uniform lower bound \\
\midrule
0.250000 & 0.5300 \\
0.287500 & 0.5033 \\
0.325000 & 0.4765 \\
0.371875 & 0.4431 \\
0.437500 & 0.3963 \\
\bottomrule
\end{tabular}
\end{table}

\section{Semantic Errors and Lyapunov-Risk Coupling}
\label{sec:semantic-risk}

\subsection{Lyapunov event and exceptional semantic errors}
We use the Lyapunov failure event
\begin{equation}
 E_L=\{V(y^+)>0.7V(y)+0.15\},
 \label{eq:EL}
\end{equation}

\begin{proposition}[Deterministic geometric threshold]
\label{prop:geometric-threshold}
Let $B\in\mathbb R^{d\times d}$, let $V(y)=\frac12\|y\|_2^2$, and consider the zero-input, zero-noise update $y^+=-By$ on the unrestricted state space $\mathbb R^d$. There exists a state satisfying
\[
 V(y^+)>0.7V(y)+0.15
\]
if and only if
\[
 \|B\|_2^2>0.7.
\]
For $B(H)=I-\frac12H^{-1/2}$, suppose the largest singular value is $1-1/(2\sqrt{\lambda_{\max}(H)})$. The condition is then equivalent to
\[
 \lambda_{\max}(H)>\frac{1}{4(1-\sqrt{0.7})^2}.
\]
This threshold characterizes deterministic reachability on the unrestricted state space. Under nondegenerate Gaussian noise, reachability is probabilistic. Restricting the state to the four semantic regions gives a separate geometric question.
\end{proposition}

\begin{proof}
The event inequality is equivalent to
\[
 \frac12\bigl(\|By\|_2^2-0.7\|y\|_2^2\bigr)>0.15.
\]
If $\|B\|_2^2\leq0.7$, the left-hand side is nonpositive for every $y$, so the event is impossible. If $\|B\|_2^2>0.7$, choose a unit right singular vector $v$ associated with $\|B\|_2$ and put $y=tv$. Then the left-hand side equals $\frac12t^2(\|B\|_2^2-0.7)$, which exceeds $0.15$ for sufficiently large $t$. The eigenvalue expression follows by substituting the stated formula for the largest singular value and solving the strict inequality.
\end{proof}
The semantic/action error event is
\begin{equation}
 E_S=\{j\ne i\}.
 \label{eq:ES}
\end{equation}
The error patterns fall into two classes, determined by the true
semantic label $i$ and the effective action label $j$. Ordinary
errors comprise center-to-external assignments and
external-to-different-external assignments. Exceptional errors
comprise external-to-center assignments, which need not trigger the
selected Lyapunov event.
Define
\begin{align}
 E_H&=\{i\in\{1,\ldots,m\},\ j=0\},\\
 E_G&=E_S\setminus E_H.
 \label{eq:EH-EG}
\end{align}
Thus $E_G$ consists exactly of the two ordinary-error types.

\begin{remark}[Single-point absorbing set for exceptional errors]
For the present four-class model, the directed exceptional-error graph has vertex set $\{0,1,2,3\}$ and edge set
\[
 G_H=\{(1,0),(2,0),(3,0)\}.
\]
A set $S$ is absorbing for this graph if every vertex outside $S$ has an outgoing edge into $S$. The singleton $S=\{0\}$ is absorbing, so the minimum absorbing-set size is $\nu_H^*=1$. In fact, every source class has an exceptional-error edge into the same center label. A decoder that always outputs $0$ therefore makes every source-to-output error exceptional. This graph structure rules out a positive model-wide lower bound on the ordinary-error fraction, or on the Lyapunov-event coupling, based on the error fraction alone.
\end{remark}

For a center-class state assigned an external action, the action-separation estimate gives
$\|y^+\|_2\geq r\sigma_0-b\rho$, while $\|y\|_2\leq\rho$. For an external-class state assigned a different external action, it gives
$\|y^+\|_2\geq r\sigma_1-b\delta$, while the definition of the external regions gives $\|y\|_2\leq r$. Hence the two ordinary-error margins are
\begin{align}
 \gamma_{0\to\mathrm{ext}}(B,r,\rho)
 &=\frac12\bigl(r\sigma_0-b\rho\bigr)^2
   -0.35\rho^2-0.15,\label{eq:gamma-center-ext}\\
 \gamma_{\mathrm{ext}\to\mathrm{ext}}(B,r,\delta)
 &=\frac12\bigl(r\sigma_1-b\delta\bigr)^2
   -0.35r^2-0.15.\label{eq:gamma-ext-ext}
\end{align}
Set
\begin{equation}
 \gamma_G(B,r,\rho,\delta)
 =\min\{\gamma_{0\to\mathrm{ext}},
         \gamma_{\mathrm{ext}\to\mathrm{ext}}\}.
 \label{eq:gamma-G}
\end{equation}

For an exceptional error, $y^+=-By$ and the external-region constraints imply
$r-\delta\leq\|y\|_2\leq r$. Therefore
\begin{equation}
 V(y^+)-0.7V(y)-0.15
 \leq \frac12b^2r^2-0.35(r-\delta)^2-0.15.
\end{equation}
Define
\begin{equation}
 \gamma_H(B,r,\delta)
 =0.35(r-\delta)^2+0.15-\frac12b^2r^2.
 \label{eq:gamma-H}
\end{equation}
A positive $\gamma_H$ therefore excludes exceptional errors from $E_L$.

For a correct action, $\|y^+\|_2\leq b\max\{\rho,\delta\}$. Since $V(y)\geq0$, a sufficient condition for such an action not to trigger $E_L$ is
\begin{equation}
 \gamma_C(B,\rho,\delta)
 =0.15-\frac12b^2\max\{\rho,\delta\}^2>0.
 \label{eq:gamma-C}
\end{equation}

\begin{proposition}[Parameterized Lyapunov-event alignment]
\label{prop:lyapunov-alignment}
Under the geometric assumptions of Proposition~\ref{prop:separation}, suppose in addition that
\begin{equation}
\begin{aligned}
 \gamma_G(B,r,\rho,\delta)&>0,\\
 \gamma_H(B,r,\delta)&>0,\\
 \gamma_C(B,\rho,\delta)&>0.
\end{aligned}
 \label{eq:alignment-conditions}
\end{equation}
Then, for every state in the $m+1$ semantic regions and every effective action,
\begin{equation}
 \boxed{E_L=E_G.}
 \label{eq:EL-EG-identity}
\end{equation}
In particular, $E_G\subseteq E_L$ is a deterministic consequence of the stated parameter conditions.
\end{proposition}

\begin{proof}
Write $F=V(y^+)-0.7V(y)-0.15$, so that $E_L=\{F>0\}$. For either ordinary-error type, the lower bounds in Proposition~\ref{prop:lyapunov-alignment} and the corresponding upper bound on $\|y\|_2$ give
$F\geq\gamma_G>0$. For an exceptional error, the bound defining $\gamma_H$ gives $F\leq-\gamma_H<0$. For a correct action, $V(y)\geq0$ and the bound defining $\gamma_C$ give $F\leq-\gamma_C<0$. These cases exhaust the four possible source/action relations. Thus $F>0$ holds exactly on $E_G$, proving the identity.
\end{proof}

The identity is restricted to the same state-and-label domain as Proposition~\ref{prop:separation}. For an unrestricted process in the zero-noise model,
\[
 |\Pr(E_L)-\Pr(E_G)|\leq\pi_{\rm out}+\pi_{\rm mis}.
\]
A corresponding additive-noise version follows from the strict margins. The event $E_G$ is formed from the exogenous pair $(S,J)$ using the ordinary-error classification in Proposition~\ref{prop:lyapunov-alignment}. Let $\gamma_* = \min\{\gamma_G,\gamma_H,\gamma_C\}>0$ and define
\[
 \eta_L=-2br+\sqrt{4b^2r^2+2\gamma_*}.
\]
For every state in $\mathcal R$, $\|q_j-By\|_2\leq2br$, so the noise changes $F=V(y^+)-0.7V(y)-0.15$ by at most $2br\|\xi\|_2+\tfrac12\|\xi\|_2^2$. Hence $E_L=E_G$ whenever the state and label are matched and $\|\xi\|_2<\eta_L$. In particular,
\[
\begin{aligned}
 |\Pr(E_L)-\Pr(E_G)|&\leq\pi_{\rm out}+\pi_{\rm mis}\\
 &\quad+\Pr\!\left(Y\in\mathcal R,\ S=\iota(Y),\right.\\
 &\qquad\qquad\left.\|\xi\|_2\geq\eta_L\right).
\end{aligned}
\]

For the nominal matrix $B(H_0)$ and the original three directions, the margins evaluate to
\begin{align*}
 \gamma_{0\to\mathrm{ext}}&\approx0.1257856045,\\
 \gamma_{\mathrm{ext}\to\mathrm{ext}}&\approx0.0282539822,\\
 \gamma_H&\approx0.2438122057,\qquad
 \gamma_C\approx0.1498869493.
\end{align*}
The external-to-external ordinary-error class is the limiting case. The displayed margins describe the nominal witness. The next proposition gives a separate, explicit parameter box in which conservative spectral bounds verify all strict inequalities uniformly.

\begin{proposition}[Uniform Lyapunov-event alignment on the certified parameter box]
\label{prop:alignment-parameter-box}
Let $H_0$, $r_0$, and the three eigendirection-based action directions be as in Proposition~\ref{prop:separation-parameter-box}. Suppose
\[
\begin{aligned}
 \|H-H_0\|_2&\leq0.01,
 &r&\in[r_0-0.01,r_0+0.01],\\
 \delta&\in[0.009,0.011],
 &\rho&\in[0.018,0.022].
\end{aligned}
\]
Then all four margins in \eqref{eq:gamma-center-ext}--\eqref{eq:gamma-C} are strictly positive throughout this parameter box. More precisely, conservative bounds give
\begin{align*}
 \gamma_{0\to\mathrm{ext}}&>0.11896, &
 \gamma_{\mathrm{ext}\to\mathrm{ext}}&>0.00291,\\
 \gamma_H&>0.22708, &
 \gamma_C&>0.14986.
\end{align*}
Consequently, the pointwise identity $E_L=E_G$ in Proposition~\ref{prop:lyapunov-alignment} holds uniformly over this entire parameter family in the zero-noise model.
\end{proposition}

\begin{proof}
Proposition~\ref{prop:separation-parameter-box} supplies the uniform bounds
\[
 b\leq0.752139,\qquad
 \sigma_0\geq0.613485,\qquad
 \sigma_1\geq0.969879.
\]
Write $r_-=r_0-0.01$ and $r_+=r_0+0.01$. Since all lower-bound factors in the two ordinary-error expressions are positive on the certified box, monotonicity gives
\begin{align*}
 \gamma_{0\to\mathrm{ext}}
 &\geq\tfrac12(r_-\,0.613485-0.752139\cdot0.022)^2\\
 &\quad-0.35(0.022)^2-0.15>0.11896,\\[2pt]
 \gamma_{\mathrm{ext}\to\mathrm{ext}}
 &\geq\tfrac12(r_-\,0.969879-0.752139\cdot0.011)^2\\
 &\quad-0.35r_+^2-0.15>0.00291.
\end{align*}
For the exceptional-error margin, the lower bound is minimized by the largest admissible $\delta$ in its positive term and by $r_+$ in its negative term, yielding
\begin{align*}
 \gamma_H&\geq0.35(r_--0.011)^2+0.15\\
 &\quad-\tfrac12(0.752139)^2r_+^2>0.22708.
\end{align*}
Finally, $\max\{\rho,\delta\}\leq0.022$, so
\[
 \gamma_C\geq0.15-\tfrac12(0.752139)^2(0.022)^2>0.14986.
\]
All four inequalities are strict. Proposition~\ref{prop:lyapunov-alignment} therefore applies at every point of the parameter box.
\end{proof}

Since $E_H\subseteq E_S$, define
\begin{equation}
\begin{aligned}
 \eta&=\Pp(E_H\mid E_S),\\
 q_G&=\Pp(E_L\mid E_G),\\
 q_H&=\Pp(E_L\mid E_H).
\end{aligned}
 \label{eq:eta-qg}
\end{equation}
whenever the conditioning events have positive probability. If one of these events has zero probability, we set its weighted contribution to zero. The overall conditional coupling is $q=\Pp(E_L\mid E_S)$. The disjoint decomposition $E_S=E_G\,\dot\cup\,E_H$ gives the exact identity
\begin{equation}
 q=(1-\eta)q_G+\eta q_H.
 \label{eq:exact-error-composition}
\end{equation}
Whenever the three margins in Proposition~\ref{prop:lyapunov-alignment} are positive, correct actions and exceptional errors do not trigger $E_L$, while every ordinary error does. Thus $E_L=E_G$ pointwise in the zero-noise model, $q_G=1$, and $q_H=0$. In this regime,
\begin{equation}
 q=1-\eta,\qquad p_L=p_e(1-\eta),
 \label{eq:sharp-zero-noise-coupling}
\end{equation}
where $p_e=\Pp(E_S)$ and $p_L=\Pp(E_L)$. Under additive noise, the exact event identity is not assumed. The decomposition \eqref{eq:exact-error-composition} remains valid.

\begin{proposition}[Protocol-dependent semantic--Lyapunov bridge]
\label{prop:bridge}
For any protocol-induced distribution for which the conditional probabilities are defined,
\begin{equation}
 \boxed{q\geq(1-\eta)q_G.}
 \label{eq:qbridge}
\end{equation}
In particular, if $\eta\leq\bar\eta<1$ and $q_G\geq\underline q_G>0$, then
\begin{equation}
 q\geq q_L:=(1-\bar\eta)\underline q_G>0.
 \label{eq:qL}
\end{equation}
\end{proposition}

\begin{proof}
Since $E_S$ is the disjoint union of $E_H$ and $E_G$,
\begin{align*}
 q&=\Pp(E_L\mid E_S)\\
 &=\Pp(E_L\mid E_H)\Pp(E_H\mid E_S)
 +\Pp(E_L\mid E_G)\Pp(E_G\mid E_S)\\
 &\geq q_G(1-\eta),
\end{align*}
where the first term is nonnegative. This proves \eqref{eq:qbridge}.
\end{proof}

\begin{proposition}[$K$-class semantic-success--coupling non-identifiability]
\label{prop:success-coupling-impossibility}
Assume the strict deterministic margins in \eqref{eq:alignment-conditions} and a uniform source on $K$ semantic classes, consisting of one center class and $K-1$ external classes, where $K\geq3$. Consider the receiver-realizable $K$-message noiseless protocol, with randomized encoding and a deterministic decoder that applies the action named by the received message. Let $s=\Pp(J=Y)$ and $q=\Pp(E_L\mid E_S)$ when $s<1$. For every
\[
 s\in[1/K,1),\qquad q_0\in[0,1],
\]
there exists such a protocol satisfying
\begin{equation}
 \Pp(J=Y)=s,\qquad q=q_0,\qquad p_L=(1-s)q_0.
 \label{eq:attainable-success-coupling-envelope}
\end{equation}
Thus, at every feasible success probability, the attainable conditional-coupling set is $[0,1]$.
\end{proposition}

\begin{proof}
Let the external labels be indexed cyclically by $1,\ldots,K-1$, and let $\pi(i)=i+1$ modulo $K-1$. Since $K\geq3$, this is a derangement. Set $\alpha=(Ks-1)/(K-1)\in[0,1)$. For source symbol $Y=0$, the encoder sends message $0$. For each external source symbol $Y=i$, it sends message $i$ with probability $\alpha$, message $0$ with probability $(1-\alpha)(1-q_0)$, and message $\pi(i)$ with probability $(1-\alpha)q_0$. The encoder randomization is independent of source and channel randomness. The decoder maps each received message to its labelled action and reconstruction.

The center class is always decoded correctly, while each external class is decoded correctly with probability $\alpha$. Uniformity therefore gives
\[
\Pp(J=Y)=\frac1K+\frac{K-1}{K}\alpha=s,
\qquad p_e=1-s.
\]
Every error is either an external-to-center exceptional error or an external-to-different-external ordinary error. Their conditional proportions are $1-q_0$ and $q_0$, respectively. Under the deterministic alignment identity $E_L=E_G$, it follows that $q=q_0$ and $p_L=(1-s)q_0$. Both endpoints are included.
\end{proof}

For every $K\geq3$, the receiver-realizable $K$-message class therefore admits the full coupling interval at each success probability in $[1/K,1)$. In particular, semantic success probability alone places no positive lower bound on $q$, even as the number of semantic classes increases.

A positive bridge bound therefore requires information about the residual-error composition, represented by $\eta$ and $q_G$. These quantities depend on the encoder, decoder, channel, and evaluation law. A bound on them yields a corresponding lower bound on $q$ through the bridge inequality.

In the finite-alphabet packet model, the source law, public codebook, packet-erasure probabilities, decoder, and fallback rule are available before transmission. Conditional on these objects, the discrete source and packet outcomes can therefore be enumerated or sampled to evaluate the error composition without observing the future channel realization. Under the noiseless strict-margin model, the event identity gives $q_G=1$ and $q_H=0$ exactly, so the remaining quantity $\eta$ is determined by the protocol-induced split between exceptional and ordinary errors. With additive state noise, $q_G$ and $q_H$ also depend on the prescribed state and noise laws. Exact integration may be costly, but they can be estimated by repeated operational blocks. Proposition~\ref{prop:fixed-codebook-coupling} and \eqref{eq:fixed-codebook-hoeffding} provide a direct finite-sample lower confidence bound for the aggregate fixed-codebook coupling $q_c$. This avoids estimating the two components separately. The Hoeffding bound estimates aggregate coupling $q_c=q$ conditional on the realized codebook. Estimating the components separately requires recording exceptional and ordinary error counts.

\section{Operational Communication and Control-Cost Design}
\label{sec:operational}

\subsection{Finite-blocklength operational communication model}
\label{subsec:operational-model}
We formulate the converse for a finite-blocklength communication system whose message alphabet, channel output, decoder, and transmitted rate are explicit. The source is
\begin{equation}
 Y^N=(Y_1,\ldots,Y_N),\qquad Y_t\overset{\mathrm{iid}}{\sim}\operatorname{Unif}\{0,1,2,3\}.
 \label{eq:operational-source}
\end{equation}
Thus $H(Y^N)=2N$ bits. The public codebook collection is denoted by $\mathsf C$. It is drawn once from a prescribed randomized ensemble before the source block is generated, is available to both encoder and decoder, and remains fixed throughout that block. The ensemble draw is independent of the source and channel randomization. Probabilities in the ensemble coupling result average over this initial draw as well as the subsequent operational randomness. Conditional on a realized codebook, the corresponding fixed-codebook law need not have coordinate-permutation symmetry.

For the control evaluation, the semantic symbol also selects a physical state region. Conditional on $Y_t=i$, the transformed state $y_t$ is drawn from a prespecified distribution $\mu_i$ supported on $\mathcal R_i$ in \eqref{eq:regions}. State draws are conditionally independent across $t$ given $Y^N$. The state sampler is fixed before code design and is used identically across coding arms. The encoder knows the family $\{\mu_i\}_{i=0}^3$ but does not observe the realized $y_t$. Given the decoded effective action $J_t=j$, the plant applies action $q_j$ and evolves according to \eqref{eq:update} or its noisy version. Thus the source label, received message, reconstructed label, and applied action are distinct objects with an explicit joint law.

A three-layer encoder selects one index per layer,
\begin{equation}
 (K_0,K_1,K_2)=f_N(Y^N;\mathsf C),\qquad K_\ell\in\{1,\ldots,L_\ell\},
 \label{eq:layer-index-encoder}
\end{equation}
where $L_\ell$ is the number of admissible indices in layer $\ell$. For a nested path $(k_0,k_1,k_2)$, packet $0$ carries the Base index $k_0$, packet $1$ carries the local child index $k_1$, and packet $2$ carries the local child index $k_2$. An enhancement index is interpreted only when every preceding packet in the path has been received. The decoder therefore uses the deepest successfully received contiguous prefix. A later packet received after an earlier erasure is counted in the physical bit budget but cannot be decoded. Each index is represented by a fixed-length binary label of length
$b_\ell=\lceil\log_2 L_\ell\rceil$. Unused binary labels, if any, are invalid codewords. The transmitted message is the concatenation
\begin{equation}
 \begin{aligned}
 X&=(X_0,X_1,X_2)\in\mathcal X_N,\qquad
 \mathcal X_N:=\{0,1\}^{b_0+b_1+b_2},\\
 b_N&:=b_0+b_1+b_2.
 \end{aligned}
 \label{eq:transmitted-message}
\end{equation}
A one-packet non-layered code is included as the special case $L_1=L_2=1$, with erasures confined to the first packet. The offered finite-blocklength rate is therefore
\begin{equation}
 R_N:=\frac{b_N}{N}
 =\frac{\sum_{\ell=0}^2\lceil\log_2 L_\ell\rceil}{N}
 \quad\text{bits per source symbol}.
 \label{eq:operational-rate}
\end{equation}
This is a fixed-length message rate, not a capacity or a mutual information by definition.

The channel is a three-layer packet-erasure channel. Let
$S=(S_0,S_1,S_2)\in\{0,1\}^3$, where $S_\ell=1$ denotes erasure of the complete layer-$\ell$ packet. Conditional on $X$ and $S$, the received message is
\begin{equation}
 M_\ell=\begin{cases}
 X_\ell,&S_\ell=0,\\
 \bot,&S_\ell=1,
 \end{cases}
 \qquad \ell=0,1,2.
 \label{eq:layer-erasure-channel}
\end{equation}
The erasure vector is drawn from a prespecified law $P_S$ independently of both the source and the public codebook. Independent layer erasures are a special case with
$P_S(s)=\prod_{\ell=0}^2q_\ell^{s_\ell}(1-q_\ell)^{1-s_\ell}$. The three erasure indicators apply to complete layer packets, not to individual source coordinates, and therefore remain unchanged under a simultaneous permutation of the $N$ source coordinates.
The received-message alphabet is $\mathcal M_N=\prod_{\ell=0}^2(\{0,1\}^{b_\ell}\cup\{\bot\})$. The receiver observes both $M$ and $S$. The erasure pattern is not free source information. It is channel state, independent of $Y^N$, and the decoder is conditioned on it explicitly.
Packet boundaries and layer identities are fixed by the protocol and require no transmitted header bits in this packet-level model. Any implementation that uses non-negligible headers, acknowledgements, retransmissions, or feedback must add those bits to $b_N$ before reporting $R_N$.

A decoder is a deterministic map
\begin{equation}
 (\widehat Y^N,J^N)=g_N(M,S;\mathsf C),
 \label{eq:operational-decoder}
\end{equation}
where $\widehat Y^N$ is the semantic reconstruction and $J^N$ is the effective action sequence after the specified fallback rule. Both outputs must be functions only of the received packets, the observed erasure pattern, and the public codebook. In particular, a fallback rule that requires access to the unobserved source block is not an admissible decoder rule. Randomized encoders or decoders can be included by adding their independent random seeds to the public conditioning variable and to the operational specification.

For the randomized codebook generator used in the operational experiment, Base coordinates are independent and uniform on the four-symbol alphabet. Each child coordinate is copied from its parent except for an independent mutation, in which case it is replaced uniformly by one of the other three symbols. Grandchildren are generated by the same coordinatewise rule from their respective parents. The flat codebook is generated with independent uniform coordinates. These constructions are invariant in distribution under a common permutation of all $N$ coordinates. The layered encoder minimizes a weighted sum of Hamming distances over the finite path set and uses the first minimizer in a fixed path ordering. A coordinate permutation leaves every path cost unchanged, so this tie rule leaves the selected path indices unchanged. The decoder outputs the corresponding permuted codeword sequences and applies a coordinatewise constant fallback. Thus the implemented encoder and decoder satisfy the permutation-equivariance conditions used in the argument, including when path costs are tied.

\subsection{Source-conditioned control risk}
\label{subsec:conditional-control-risk}
The sender observes the source block and the public codebook, but not the realized control state, the future plant noise, or the packet-erasure realization. This information constraint is part of the operational model. For the numerical state law used in the matched experiments, conditional on source symbol $Y_t=0$, the transformed state $y_t$ is uniform on the ball $B(0,\rho)$. Conditional on $Y_t=i\in\{1,2,3\}$, it is uniform on
\[
 B\bigl((r-\delta/2)w_i,\delta/2\bigr).
\]
These balls lie in the corresponding semantic regions in \eqref{eq:regions}. The plant noise is independent and satisfies $\xi_t\sim\mathcal N(0,\sigma_y^2I_3)$, and the noisy update is
\begin{equation}
 \begin{aligned}
 y_t^+&=a_{J_t}-B(H)y_t+\xi_t,\\
 a_0&=0,\qquad a_i=B(H)rw_i,\quad i=1,2,3.
 \end{aligned}
 \label{eq:conditional-risk-update}
\end{equation}
Write $E_{L,t}=\{V(y_t^+)>0.7V(y_t)+0.15\}$ and
$p_{L,N}=N^{-1}\sum_{t=1}^N\Pp(E_{L,t})$.

For a source class $s$ and an applied action $j$, define the conditional one-step control risk
\begin{equation}
 R_{\sigma_y}(s,j)
 :=\int_{\mathcal R_s}\ell_{\sigma_y}(z,j)\,\mu_s(dz),
 \label{eq:conditional-risk-matrix}
\end{equation}
where $\mu_s$ is the conditional law of the transformed state given source symbol $Y_t=s$, and $\ell_{\sigma_y}(z,j)$ is the Gaussian-noise probability specified in \eqref{eq:noncentral-risk}. Equivalently, for $\sigma_y>0$, let $z_j(y)=a_j-B(H)y$ and $T(y)=0.7\|y\|_2^2+0.3$. Then
\begin{align}
 \ell_{\sigma_y}(y,j)
 &=\Pr\{\|z_j(y)+\xi\|_2^2>T(y)\mid y\}\notag\\
 &=\overline F_{\chi'^2_3(\lambda_j(y))}
       \!\left(\frac{T(y)}{\sigma_y^2}\right),
 \qquad
 \lambda_j(y)=\frac{\|z_j(y)\|_2^2}{\sigma_y^2},
 \label{eq:noncentral-risk}
\end{align}
so that $R_{\sigma_y}(s,j)=\int\ell_{\sigma_y}(y,j)\,\mu_s(dy)$. At $\sigma_y=0$, the inner probability is the corresponding deterministic event indicator.

\begin{proposition}[Exact conditional-risk representation]
\label{prop:conditional-risk-representation}
Suppose the encoder and decoder use only the source block, the public codebook, the known erasure law, and the received packets and erasure pattern, respectively. Suppose also that, conditional on the source block, the state and plant-noise draws are independent of the channel and codebook randomization and are independent across symbols. Then the block-averaged Lyapunov risk satisfies
\begin{equation}
 \boxed{
 p_{L,N}=\frac1N\sum_{t=1}^N
 \mathbb E\bigl[R_{\sigma_y}(Y_t,J_t)\bigr].}
 \label{eq:block-risk-matrix}
\end{equation}
The expectation on the right is over the source, codebook, and packet-erasure law. In particular, the encoder can evaluate the conditional-risk objective without observing the realized state, plant noise, or erasure pattern.
\end{proposition}

\begin{proof}
Condition on the complete source block, codebook, and erasure pattern. Under the stated information constraint, $J_t$ is then fixed and is independent of the state and plant-noise draws conditional on $Y_t$. The conditional probability of the Lyapunov event is therefore $R_{\sigma_y}(Y_t,J_t)$. Taking expectations and averaging over $t$ gives \eqref{eq:block-risk-matrix} by the tower property.
\end{proof}

For the nominal geometry \eqref{eq:nominal-H}, the state sampler specified in Section~\ref{sec:operational}, and $\sigma_y=0.005$, an outer Monte Carlo integration with 20 batches of 50,000 conditional state draws per source class, using the noncentral chi-square survival function for the inner Gaussian-noise probability, gives the estimates in Table~\ref{tab:conditional-risk-matrix}. The entries are numerically close to a binary ordinary-error indicator. External-to-center errors have negligible risk, whereas center-to-external and external-to-different-external errors have risk numerically indistinguishable from one. The reported batch-mean standard errors are at most $5.91\times10^{-14}$. The near-zero and near-one values are numerical estimates at this noise level, not exact identities or certified tail bounds. In particular, the Gaussian noise has unbounded support, so the zero-noise event identity in Proposition~\ref{prop:lyapunov-alignment} must not be asserted pointwise for $\sigma_y>0$.

\begin{table}[ht]
\centering\small
\caption{Monte Carlo estimates of the conditional control-risk matrix $R_{0.005}(s,j)$. Rows are source classes and columns are applied actions. Each source class uses 1,000,000 conditional state draws in 20 batches.}
\label{tab:conditional-risk-matrix}
\setlength{\tabcolsep}{3.5pt}
\footnotesize
\begin{tabular}{c|rrrr}
\toprule
$s\backslash j$ & $0$ & $1$ & $2$ & $3$\\
\midrule
$0$ & $0.00000000$ & $1.00000000$ & $1.00000000$ & $1.00000000$\\
$1$ & $0.00000000$ & $0.00000000$ & $1.00000000$ & $1.00000000$\\
$2$ & $0.00000000$ & $1.00000000$ & $0.00000000$ & $0.99999999$\\
$3$ & $0.00000000$ & $1.00000000$ & $0.99999999$ & $0.00000000$\\
\bottomrule
\end{tabular}
\end{table}

The matrix also explains why the binary event rate cannot serve as a non-gameable control objective. The exceptional transitions $s>0\to j=0$ have negligible event probability. We therefore introduce a continuous excess-drift cost. Let $c_s$ and $r_s$ denote the center and radius of the uniform ball used to sample the state conditional on source class $s$, with $c_0=0$, $r_0=\rho$, $c_s=(r-\delta/2)w_s$ and $r_s=\delta/2$ for $s=1,2,3$. For $a_j=B(H)rw_j$ when $j>0$ and $a_0=0$, the conditional mean and covariance are
\[
 \mathbb E[Y\mid S=s]=c_s,\qquad
 \operatorname{Cov}(Y\mid S=s)=\frac{r_s^2}{5}I_3.
\]
Define the expected one-step Lyapunov drift under action $j$ by
\begin{align}
 G_{\sigma_y}(s,j)
 :={}&\mathbb E[V(Y^+)-V(Y)\mid S=s,J=j]\notag\\
 ={}&\frac12\Bigl[\|a_j-B(H)c_s\|_2^2
 +\frac{r_s^2}{5}\|B(H)\|_F^2+3\sigma_y^2\\
 &\hspace{1.8em}-\|c_s\|_2^2-\frac{3r_s^2}{5}\Bigr].
 \label{eq:continuous-drift-matrix}
\end{align}
The continuous excess-drift cost is the difference from the correct-action drift,
\begin{equation}
 L_{\sigma_y}(s,j):=G_{\sigma_y}(s,j)-G_{\sigma_y}(s,s).
 \label{eq:continuous-excess-drift}
\end{equation}
The state-covariance and noise terms cancel in this difference. In particular,
\[
 L_{\sigma_y}(s,j)=\frac12\left(\|a_j-B(H)c_s\|_2^2-\|a_s-B(H)c_s\|_2^2\right),
\]
so the matrix is independent of the common isotropic noise variance. It measures the loss in one-step Lyapunov decrease relative to applying the correct action from the same source-conditioned state distribution.

For the nominal matrix $H_0$, $r=\sqrt{1.52}$, $\delta=0.01$, and $\rho=0.02$, direct evaluation gives
\begin{equation}
 L_{\sigma_y}\approx
 \begin{bmatrix}
 0&0.429593&0.287209&0.287209\\
 0.426108&0&1.141167&1.141167\\
 0.284879&1.142322&0&0.716326\\
 0.284879&1.142322&0.716326&0
 \end{bmatrix}.
 \label{eq:continuous-excess-drift-numeric}
\end{equation}
Every off-diagonal entry is strictly positive. The smallest is approximately $0.284879$. Thus, for this nominal construction,
\begin{equation}
 \mathbb E[L_{\sigma_y}(S,J)]
 \geq 0.284879\,\mathbb P(J\ne S).
 \label{eq:continuous-cost-error-bound}
\end{equation}
For an operational length-$N$ protocol, the corresponding block-averaged
continuous excess-drift objective is
\begin{equation}
 J_{L,N}:=\frac1N\sum_{t=1}^N\mathbb E[L_{\sigma_y}(Y_t,J_t)].
 \label{eq:block-continuous-cost}
\end{equation}
The expectation is over the source, public codebook, and packet-erasure
law. It measures source--action cost under the prescribed
source-conditioned state law. Trajectory-level consequences are
evaluated separately.

Unlike the binary event, this metric assigns a positive penalty to every wrong action, including an external source class mapped to the center action. The nominal calculation can be sharpened analytically. Put
\begin{equation}
 g(\lambda)=\left(1-\frac{1}{2\sqrt{\lambda}}\right)^2,
 \qquad u=g(\lambda_2(H)),\quad v=g(\lambda_3(H)).
 \label{eq:continuous-spectral-map}
\end{equation}
For the three-direction construction, the seven distinct off-diagonal entries are
\begin{align}
\begin{aligned}
 L_{\sigma_y}(0,1)&=\frac{r^2v}{2},\\
 L_{\sigma_y}(0,2)=L_{\sigma_y}(0,3)&=\frac{r^2(3u+v)}8,\\
 L_{\sigma_y}(1,0)&=\frac{r(r-\delta)v}{2},\\
 L_{\sigma_y}(2,0)=L_{\sigma_y}(3,0)&=\frac{r(r-\delta)(3u+v)}8,\\
 L_{\sigma_y}(1,2)=L_{\sigma_y}(1,3)
 &=\frac r2\left[\frac{r(3u+9v)}4-\frac{3\delta v}{2}\right],\\
 L_{\sigma_y}(2,1)=L_{\sigma_y}(3,1)
 &=\frac r2\left[\frac{r(3u+9v)}4-\frac{3\delta(u+v)}4\right],\\
 L_{\sigma_y}(2,3)=L_{\sigma_y}(3,2)
 &=\frac{3ru}{2}\left(r-\frac{\delta}{2}\right).
\end{aligned}
 \label{eq:continuous-drift-closed-form}
\end{align}
These expressions do not depend on $\sigma_y$, as already implied by the cancellation in the definition of $L_{\sigma_y}$. They are increasing in each of $u$ and $v$ whenever $0<\delta<r$ and $0<u<v$.

\begin{proposition}[$H$-only spectral robustness radius for the nominal excess-drift cost]
\label{prop:continuous-drift-robustness}
Fix the geometric parameters at $r=r_0=\sqrt{1.52}$ and $\delta=\delta_0=0.01$, and perturb only the symmetric matrix $H$ in spectral norm about $H_0$. Let $\lambda_{2,0}<\lambda_{3,0}$ be the two largest eigenvalues of $H_0$, and define
\[
 m_0=\frac{r_0(r_0-\delta_0)}8
 \left[3g(\lambda_{2,0})+g(\lambda_{3,0})\right].
\]
For $0\leq\varepsilon\leq0.224$, put
\begin{equation}
 m_*(\varepsilon)=\frac{r_0(r_0-\delta_0)}8
 \left[3g(\lambda_{2,0}-\varepsilon)
       +g(\lambda_{3,0}-\varepsilon)\right].
 \label{eq:continuous-robust-profile}
\end{equation}
Then
\begin{equation}
 \begin{aligned}
 \inf_{\substack{H=H^\top\succ0\\
 \|H-H_0\|_2\leq\varepsilon}}
 m(H,r_0,\delta_0)&=m_*(\varepsilon),\\
 m(H,r,\delta)&:=\min_{s\ne j}L_{\sigma_y}(s,j).
 \end{aligned}
 \label{eq:continuous-robust-minimum}
\end{equation}
and the infimum is attained at $H=H_0-\varepsilon I$. In particular, the unique radius $\varepsilon_{90}$ satisfying
\begin{equation}
 m_*(\varepsilon_{90})=0.9m_0
 \label{eq:continuous-90-radius}
\end{equation}
is the exact $H$-only spectral-norm radius at which the minimum off-diagonal excess-drift cost reaches $90\%$ of its nominal value, with $r=r_0$ and $\delta=\delta_0$ fixed.
\end{proposition}

\begin{proof}
For $\lambda>1/4$,
\[
 g'(\lambda)=\frac{1-\frac{1}{2\sqrt{\lambda}}}{2\lambda^{3/2}}>0.
\]
For every $0\leq\varepsilon\leq0.224$, Weyl's eigenvalue inequality gives\cite{HornJohnson2013}
\[
 |\lambda_k(H)-\lambda_{k,0}|\leq\varepsilon,
 \qquad k=1,2,3,
\]
whenever $\|H-H_0\|_2\leq\varepsilon$. The nominal eigenvalue brackets established in Proposition~\ref{prop:separation-parameter-box} therefore imply $\lambda_1(H)>0.41558$, $\lambda_1(H)<0.86359$, $\lambda_2(H)>1.07709$, $\lambda_2(H)<1.52511$, $\lambda_3(H)>3.83531$, and $\lambda_3(H)<4.28333$. All such matrices remain positive definite with simple spectrum. In particular, $\lambda_2(H)>1$ and $\lambda_3(H)<5$. Thus $u=g(\lambda_2(H))$ and $v=g(\lambda_3(H))$ satisfy $1/4<u<v<3/4$. All seven distinct off-diagonal entries in \eqref{eq:continuous-drift-closed-form} are increasing in $u$ and $v$. Each is therefore bounded below by its value at the simultaneous spectral shift $H_0-\varepsilon I$. This lower bound is attained by that matrix, whose distance from $H_0$ is exactly $\varepsilon$.

It remains to identify the smallest entry along this shift. Write
\[
\begin{aligned}
 u_\varepsilon&=g(\lambda_{2,0}-\varepsilon),\qquad
 v_\varepsilon=g(\lambda_{3,0}-\varepsilon),\\
 M_\varepsilon&=\frac{r_0(r_0-\delta_0)}8
 (3u_\varepsilon+v_\varepsilon).
\end{aligned}
\]
For $0\leq\varepsilon\leq0.224$, the nominal eigenvalue bounds imply
\[
 u_\varepsilon>g(1)=\frac14,
 \qquad v_\varepsilon<g(5)<\frac34<3u_\varepsilon,
 \qquad v_\varepsilon>u_\varepsilon.
\]
The differences between the other six distinct entries and
$M_\varepsilon=L_{\sigma_y}(2,0)=L_{\sigma_y}(3,0)$ are
\begin{align*}
 L_{\sigma_y}(0,1)-M_\varepsilon
 &=\frac{r_0}{8}\left[-3(r_0-\delta_0)u_\varepsilon
 +(3r_0+\delta_0)v_\varepsilon\right],\\
 L_{\sigma_y}(0,2)-M_\varepsilon
 &=\frac{r_0\delta_0}{8}(3u_\varepsilon+v_\varepsilon),\\
 L_{\sigma_y}(1,0)-M_\varepsilon
 &=\frac{3r_0(r_0-\delta_0)}8(v_\varepsilon-u_\varepsilon),\\
 L_{\sigma_y}(1,2)-M_\varepsilon
 &=\frac{r_0}{8}\left[8r_0v_\varepsilon
 -\delta_0(5v_\varepsilon-3u_\varepsilon)\right],\\
 L_{\sigma_y}(2,1)-M_\varepsilon
 &=\frac{r_0v_\varepsilon}{4}(4r_0-\delta_0),\\
 L_{\sigma_y}(2,3)-M_\varepsilon
 &=\frac{r_0}{8}\left[(9r_0-3\delta_0)u_\varepsilon
 -(r_0-\delta_0)v_\varepsilon\right].
\end{align*}
All six differences are strictly positive. For the first, use $v_\varepsilon>u_\varepsilon$ to bound the bracket below by $4\delta_0u_\varepsilon$. The second, third, and fifth are immediately positive. For the fourth, the bracket is greater than $(8r_0-5\delta_0)v_\varepsilon>0$. For the last, $v_\varepsilon<3u_\varepsilon$ gives a lower bound of $6r_0u_\varepsilon>0$. Hence $M_\varepsilon$ is the minimum entry throughout the interval, proving \eqref{eq:continuous-robust-minimum}.

Since $g$ is strictly increasing, $m_*(\varepsilon)$ is strictly decreasing. The residual $m_*(\varepsilon)-0.9m_0$ equals approximately $1.36617\times10^{-6}$ at $\varepsilon=0.22369$ and $-3.73887\times10^{-8}$ at $\varepsilon=0.22370$. Hence $0.22369<\varepsilon_{90}<0.22370$. Any radius $\varepsilon>\varepsilon_{90}$ contains $H_0-\varepsilon' I$ for some $\varepsilon'\in(\varepsilon_{90},\min\{\varepsilon,0.224\})$, at which the minimum is strictly below $0.9m_0$. This proves the maximality of $\varepsilon_{90}$.
\end{proof}

For the nominal matrix,
\[
 m_0\approx0.2848793259,\qquad
 \varepsilon_{90}\approx0.2236997336,
\]
and the minimum at the critical radius is
\[
 0.9m_0\approx0.2563913933.
\]
The profile \eqref{eq:continuous-robust-profile} is exact on the stated radius interval, and the displayed value of $\varepsilon_{90}$ is its numerical evaluation. It gives the spectral-norm robustness radius of the nominal source-conditioned matrix cost under perturbations of $H$, with $r=r_0$ and $\delta=\delta_0$ fixed. Since the matrix is independent of $\rho$, the result concerns no variation in that parameter.

The same cost admits a direct sensitivity analysis when the conditional
state law changes while the system matrix and actions remain fixed. Let
$m_s=\mathbb E[Y\mid S=s]$ and write $m_s=c_s+\Delta_s$. For a
common additive disturbance $\xi$ satisfying
$\mathbb E[\xi\mid Y,S]=0$, define the pairwise excess drift by
\[
\begin{aligned}
\mathcal L_\mu(s,j):=\frac12\mathbb E\bigl[
 &\|a_j-BY+\xi\|^2\\[-1mm]
 &-\|a_s-BY+\xi\|^2\mid S=s\bigr].
\end{aligned}
\]
The common disturbance terms cancel, leaving a quantity that depends on
the conditional state law only through its mean.

\begin{proposition}[Exact sensitivity to conditional-mean shifts]
\label{prop:mean-shift-excess-drift}
For any conditional state law with finite first moment,
\[
\begin{aligned}
\mathcal L_\mu(s,j)
 &=\frac12\left(\|a_j-Bm_s\|^2-\|a_s-Bm_s\|^2\right)\notag\\
 &=L_{\mathrm{nom}}(s,j)
   -(a_j-a_s)^\top B\Delta_s,
\end{aligned}
\label{eq:mean-shift-exact}
\]
where $L_{\mathrm{nom}}$ is the nominal cost evaluated at $m_s=c_s$.
Consequently, if $\|\Delta_s\|\leq d_s$, then
\[
\mathcal L_\mu(s,j)\geq
 L_{\mathrm{nom}}(s,j)-C_{sj}d_s,
\qquad
 C_{sj}:=\|B^\top(a_j-a_s)\|.
\label{eq:mean-shift-bound}
\]
For each fixed pair $(s,j)$, this lower bound is the exact minimum over
the ball $\{\Delta_s:\|\Delta_s\|\leq d_s\}$.
\end{proposition}

\begin{proof}
Expanding the difference of the two squared norms cancels the common
quadratic terms in $BY$ and $\xi$. The conditional mean-zero property
of $\xi$ removes the remaining disturbance cross term. Taking the
conditional expectation therefore replaces $Y$ by $m_s$, which gives
the first equality. Substituting $m_s=c_s+\Delta_s$ and expanding the
squares gives the second equality. Finally,
\[
 (a_j-a_s)^\top B\Delta_s
 \leq \|B^\top(a_j-a_s)\|\,\|\Delta_s\|
 \leq C_{sj}d_s.
\]
Equality in the worst case is attained by taking $\Delta_s$ in the
direction of $B^\top(a_j-a_s)$ with norm $d_s$ (when this vector is
nonzero). This proves the claim.
\end{proof}

For the nominal model, the sensitivity matrix is
{\small
\[
C=\begin{bmatrix}
0&0.69689124&0.48462318&0.48462318\\
0.69689124&0&1.09825973&1.09825973\\
0.48462318&1.09825973&0&0.67363277\\
0.48462318&1.09825973&0.67363277&0
\end{bmatrix}.
\]
}
Taking $d_0=0.02$ and $d_s=0.005$ for $s=1,2,3$ gives the entrywise
worst-case lower-bound matrix
{\small
\[
\underline L=\begin{bmatrix}
0&0.41565479&0.27751643&0.27751643\\
0.42262370&0&1.13567614&1.13567614\\
0.28245621&1.13683103&0&0.71295790\\
0.28245621&1.13683103&0.71295790&0
\end{bmatrix}.
\]
}
Its smallest off-diagonal entry is $0.2775164340$, which is positive
and equals $97.4154\%$ of the nominal minimum
$m_0=0.28487932588458925$. Thus the nominal positive separation of
source--action costs persists throughout these conditional-mean
perturbation radii.

Under the operational model in Section~\ref{subsec:operational-model}, the
nominal block cost is an expectation over the source, public codebook,
and packet-erasure law. The encoder and decoder do not observe the
realized physical state, and the effective action $J_t$ is determined
by the source block, codebook, and received packets. Conditional on the
source block, the state sampler is independent of the channel and
codebook randomization. Consequently, the dependence of the physical
state trajectory on preceding protocol actions does not alter the
source--action law used in $J_{L,N}$.

For $K$ replayed source blocks, let $N_{sj}$ be the total number of
coordinates with source--action pair $(s,j)$ across the $KN$
evaluated coordinates. The empirical pair score is
\[
 \widehat J_{L,N}
 =\frac{1}{KN}\sum_{s=0}^3\sum_{j=0}^3
 N_{sj}L_{\sigma_y}(s,j).
\]
When the replay is generated under the stated operational law, this is
a sample estimator of the corresponding nominal source--action cost.
If a codebook is held fixed across the replay blocks, its conditional
expectation is the corresponding fixed-codebook cost. The state
trajectory does not enter this estimator because $L_{\sigma_y}$ has
already averaged the one-step excess drift over the prescribed
source-conditioned state law.

This pair score is distinct from the realized change in Lyapunov value
along a closed-loop trajectory, which depends on the actual state and
plant disturbance. The earlier closed-loop comparison therefore
reports the actual LQR trajectory cost and a separate realized
one-step counterfactual drift difference evaluated at each observed
state and disturbance. The continuous-cost selector experiment uses
the empirical pair score to estimate the nominal source--action
objective, while the closed-loop study separately reports realized
trajectory performance.

The event-risk matrix and the continuous excess-drift matrix provide alternative control-loss coordinates for the attainable fidelity--risk region. Neither is identified with the realized closed-loop trajectory cost.

\subsection{Protocol-induced fidelity--risk region}
\label{subsec:protocol-performance-region}
The operational model induces a finite family of attainable fidelity--risk
pairs. This family is determined by the complete encoder, packet decoder,
and fallback rule, rather than by the reconstruction map alone. Let
$\Pi_N$ denote the set of deterministic length-$N$ protocols admitted by
\eqref{eq:layer-index-encoder}--\eqref{eq:operational-decoder}, with the
source law, public-codebook ensemble, and packet-erasure law held fixed.
For $\pi\in\Pi_N$, let $\mathsf{ch}_N(x,\zeta)$ denote the received
packet tuple produced by applying the packet-erasure channel
\eqref{eq:layer-erasure-channel} to transmitted message $x$ under erasure
pattern $\zeta$. The induced joint distribution is
\begin{align}
&P_\pi(y,c,\zeta,\hat y,j) \notag\\
&\quad=P_Y(y)P_{\mathsf C}(c)P_S(\zeta)\notag\\
&\qquad\times\mathbf 1\!\left\{(\hat y,j)=
 g_\pi\bigl(\mathsf{ch}_N(f_\pi(y;c),\zeta),\zeta;c\bigr)\right\}.
\label{eq:protocol-joint-law}
\end{align}
The encoder $f_\pi$ and decoder $g_\pi$ include
reconstruction, effective-action selection, and the prescribed fallback.
The explicit channel map distinguishes the transmitted packet tuple from
what the receiver observes. The factorization uses the independence of
the source, public-codebook draw, and erasure vector. Define the normalized
reconstruction distortion and a normalized control loss by
\begin{align}
 D_\pi&=\mathbb E_\pi\left[
 \frac1N\sum_{t=1}^N d(Y_t,\widehat Y_t)\right],\notag\\
 R_\pi&=\mathbb E_\pi\left[
 \frac1N\sum_{t=1}^N \ell(Y_t,J_t)\right].
\label{eq:protocol-performance-coordinates}
\end{align}
For the experiments, $d(s,\hat s)=\mathbf 1\{s\ne\hat s\}$,
while $\ell(s,j)$ may be the conditional Lyapunov-event risk
$R_{\sigma_y}(s,j)$ or the continuous excess-drift cost
$L_{\sigma_y}(s,j)$, where $s$ is the source class and $j$ is the
effective action. The corresponding finite-blocklength attainable
set is
\begin{equation}
 \mathcal A_N(P_S)=
 \{(D_\pi,R_\pi):\pi\in\Pi_N\}.
 \label{eq:attainable-performance-set}
\end{equation}
The dependence on $P_S$ is displayed because changing the erasure law
changes the induced distribution and hence the attainable set, even
when the codebook and protocol class are unchanged.

\begin{proposition}[Finite-protocol attainable region]
\label{prop:finite-protocol-region}
For fixed finite source, public-codebook, message, reconstruction, and
action alphabets, and a fixed blocklength, the set
$\mathcal A_N(P_S)$ is finite. If randomized protocols are allowed to
select a deterministic protocol according to a public auxiliary random
variable independent of the source, codebook, and channel, their
attainable fidelity--risk region is exactly
$\operatorname{conv}\mathcal A_N(P_S)$. Moreover, for every
$\alpha,\beta\geq0$,
\begin{equation}
 \min_{(D,R)\in\operatorname{conv}\mathcal A_N(P_S)}
       (\alpha D+\beta R)
 =\min_{(D,R)\in\mathcal A_N(P_S)}
       (\alpha D+\beta R).
 \label{eq:linear-scalarization-deterministic}
\end{equation}
Thus randomization fills the convex hull but cannot improve a linear
fidelity--risk scalarization beyond its best deterministic protocol.
\end{proposition}

\begin{proof}
All alphabets and the blocklength are finite, so there are finitely many
maps from source and public-codebook observations to transmitted messages,
and finitely many decoder maps from received messages, erasure patterns,
and the public codebook to reconstruction/action outputs. Hence
$\Pi_N$ and $\mathcal A_N(P_S)$ are finite. If a randomized protocol
chooses $\pi$ with probabilities $\theta_\pi$, independently of the
operational variables, linearity of expectation gives
$(D,R)=\sum_{\pi\in\Pi_N}\theta_\pi(D_\pi,R_\pi)$.
Conversely, every such convex combination is implemented by first
drawing $\pi$ with probabilities $\theta_\pi$ and then using that
deterministic protocol. This proves the convex-hull identity. A linear
functional on a finite convex hull attains its minimum at a generating
point, which gives \eqref{eq:linear-scalarization-deterministic}.
\end{proof}

The proposition concerns the finite-blocklength protocol class and the
specified source, codebook, and channel laws. It does not assert that the
attainable region is convex under deterministic operation, nor that every
Pareto-optimal point is exposed by a linear scalarization. In particular,
non-exposed points of the lower boundary may be attainable but cannot be
selected by a weighted-sum objective.

For the three-layer packet-erasure protocol, the decoder outcome is the
depth of the longest successfully received prefix. We denote the four outcomes by $F,0,1,2$, where $F$ denotes the Base-erasure
fallback, $0$ is Base-only reception, $1$ is reception through the first
refinement, and $2$ is reception of all three layers. Under independent packet erasures with
probabilities $(\epsilon_0,\epsilon_1,\epsilon_2)$, their probabilities
are
\begin{align}
 \omega_F&=\epsilon_0,\notag\\
 \omega_0&=(1-\epsilon_0)\epsilon_1,\notag\\
 \omega_1&=(1-\epsilon_0)(1-\epsilon_1)\epsilon_2,\notag\\
 \omega_2&=(1-\epsilon_0)(1-\epsilon_1)(1-\epsilon_2).
 \label{eq:four-prefix-stage-weights}
\end{align}
For a fixed protocol, let $d_a$ and $r_a$ be the conditional means of
the normalized distortion and control loss given decoder outcome $a$, for
$a\in\{F,0,1,2\}$. Since the erasure vector is independent of the source
and codebook, conditioning on an outcome changes the decoder output but
not their prior law. The law of total expectation therefore gives the
exact decomposition
\begin{equation}
 D_\pi=\sum_{a\in\{F,0,1,2\}}\omega_a d_a,
 \qquad
 R_\pi=\sum_{a\in\{F,0,1,2\}}\omega_a r_a.
 \label{eq:four-stage-performance-decomposition}
\end{equation}
This identity applies to either choice of control loss and does not
require independence among source coordinates or among the codebook
coordinates.

Fix $(\epsilon_1,\epsilon_2)$ and define the conditional enhancement
mixtures
\begin{align}
 d_E&=\epsilon_1d_0+(1-\epsilon_1)\epsilon_2d_1
 +(1-\epsilon_1)(1-\epsilon_2)d_2,\notag\\
 r_E&=\epsilon_1r_0+(1-\epsilon_1)\epsilon_2r_1
 +(1-\epsilon_1)(1-\epsilon_2)r_2.
 \label{eq:enhancement-mixture-costs}
\end{align}
Then varying only the Base-packet erasure probability yields
\begin{equation}
 D_\pi(\epsilon_0)=d_E+\epsilon_0(d_F-d_E),\qquad
 R_\pi(\epsilon_0)=r_E+\epsilon_0(r_F-r_E).
 \label{eq:base-erasure-affine}
\end{equation}
Thus the performance pair moves along the line segment joining the
conditional enhancement point $(d_E,r_E)$ and the fallback point
$(d_F,r_F)$. The two coordinates need not move in the same direction.

\begin{corollary}[Exact condition for a fidelity--risk conflict]
\label{cor:erasure-conflict}
For a fixed protocol and fixed $(\epsilon_1,\epsilon_2)$, put
$\Delta_D=d_F-d_E$ and $\Delta_R=r_F-r_E$. Increasing
$\epsilon_0$ increases distortion and decreases control loss, or
conversely, if and only if
\begin{equation}
 \Delta_D\Delta_R<0.
 \label{eq:erasure-conflict-condition}
\end{equation}
If $\Delta_D\Delta_R>0$, the two criteria move in the same direction. If the product is zero, at least one criterion is unchanged. For the
weighted objective $\alpha D+\beta R$, the derivative with respect to
$\epsilon_0$ is the constant
$\alpha\Delta_D+\beta\Delta_R$. When the two increments have opposite
signs, there is a unique positive weight ratio at which this derivative
vanishes, namely $\alpha/\beta=-\Delta_R/\Delta_D$.
\end{corollary}

\begin{proof}
Both identities in \eqref{eq:base-erasure-affine} are affine in
$\epsilon_0$, with slopes $\Delta_D$ and $\Delta_R$. Their directions
are opposite exactly when the product of the slopes is negative. The
weighted-objective statement follows by differentiating the same affine
expressions.
\end{proof}

More generally, when comparing two deterministic protocols $\pi$ and $\pi'$, their
weighted-sum scores are equal only at a weight satisfying
\begin{equation}
 \alpha(D_\pi-D_{\pi'})+
 \beta(R_\pi-R_{\pi'})=0.
 \label{eq:protocol-support-switch}
\end{equation}
A preference reversal between this pair at positive weights is possible
precisely when the two protocols order the criteria oppositely. Only
pairwise equalities that lie on the lower envelope define actual changes
of the globally minimizing protocol. They are the supporting-line
boundaries of the convexified attainable set and describe the
fidelity--risk tradeoff without assuming that the deterministic
attainable set itself is convex.

\subsection{Continuous-cost-constrained code design}
\label{subsec:control-risk-design}
The continuous excess-drift matrix leads to a finite-blocklength design problem under an explicit bit budget $B$.
\begin{equation}
 \begin{aligned}
 \min_{\mathcal C,\phi,\psi}\quad &D_N^{\rm rec}(\mathcal C,\phi,\psi)\\
 \text{subject to}\quad
 &J_{L,N}(\mathcal C,\phi,\psi)\leq\varepsilon_L,\\
 &b_N\leq B,
 \end{aligned}
 \label{eq:risk-constrained-design}
\end{equation}
where $\phi$ and $\psi$ are the encoder and decoder, $\mathcal C$ is the public codebook collection, and $J_{L,N}$ is the block-averaged continuous excess-drift objective defined in \eqref{eq:block-continuous-cost}. The binary event-risk matrix $R_{\sigma_y}$ remains useful for reproducing the earlier threshold-based experiments, but it is not the objective in this revised design problem. Unlike the binary event, $J_{L,N}$ charges every incorrect effective action at the nominal parameter point.

For the three-layer decoder with independent packet-erasure probabilities $(\epsilon_0,\epsilon_1,\epsilon_2)$, define the four decoder-outcome probabilities
\begin{align}
 \omega_F&=\epsilon_0,\notag\\
 \omega_0&=(1-\epsilon_0)\epsilon_1,\notag\\
 \omega_1&=(1-\epsilon_0)(1-\epsilon_1)\epsilon_2,\notag\\
 \omega_2&=(1-\epsilon_0)(1-\epsilon_1)(1-\epsilon_2).
 \label{eq:decoder-outcome-weights}
\end{align}
For a candidate nested path $(i,j,k)$, the conditional expected control-risk cost is
\begin{align}
 \mathcal J_R(i,j,k\mid m^N)
 ={}&\omega_F\sum_{t=1}^N R_{\sigma_y}(m_t,0)\notag\\
 &+\omega_0\sum_{t=1}^N R_{\sigma_y}(m_t,b_{i,t})\notag\\
 &+\omega_1\sum_{t=1}^N R_{\sigma_y}(m_t,c_{ij,t})\notag\\
 &+\omega_2\sum_{t=1}^N R_{\sigma_y}(m_t,g_{ijk,t}),
 \label{eq:path-risk-cost}
\end{align}
where $b_i,c_{ij},g_{ijk}$ are the Base, first-refinement, and second-refinement reconstruction sequences. The coefficients correspond to the four stages $F,0,1,2$, which represent Base erasure, Base-only reception, reception through the first refinement, and reception of all three layers, respectively. The corresponding expected Hamming cost $\mathcal J_D(i,j,k\mid m^N)$ is obtained by replacing each $R_{\sigma_y}(m_t,r)$ with $\mathbf1\{m_t\ne r\}$.

The historical binary-event Lagrangian family used in the reported experiments is defined by
\begin{equation}
\begin{aligned}
 (i_\lambda,j_\lambda,k_\lambda)
 &\in\arg\min_{i,j,k}\Bigl\{
 \mathcal J_D(i,j,k\mid m^N)\\
 &\hspace{2.0em}+\lambda\mathcal J_R(i,j,k\mid m^N)\Bigr\},
 \qquad \lambda\geq0.
\end{aligned}
 \label{eq:risk-aware-path-selector}
\end{equation}
The choice $\lambda=0$ recovers the Hamming-optimal path rule. Positive values trade reconstruction distortion against the historical binary-event risk. A constrained implementation selects its multiplier using development data and freezes it before held-out evaluation. The constrained formulation in \eqref{eq:risk-constrained-design} is distinct from this binary-risk Lagrangian.

For the continuous criterion, the path cost is obtained by replacing the event-risk matrix with the excess-drift matrix.
\begin{align}
 \mathcal J_L(i,j,k\mid m^N)
 ={}&\omega_F\sum_{t=1}^N L_{\sigma_y}(m_t,0)\notag\\
 &+\omega_0\sum_{t=1}^N L_{\sigma_y}(m_t,b_{i,t})\notag\\
 &+\omega_1\sum_{t=1}^N L_{\sigma_y}(m_t,c_{ij,t})\notag\\
 &+\omega_2\sum_{t=1}^N L_{\sigma_y}(m_t,g_{ijk,t}),
 \label{eq:continuous-path-cost}
\end{align}
The corresponding continuous-cost selector is
\begin{equation}
\begin{aligned}
 (i_\lambda,j_\lambda,k_\lambda)
 &\in\arg\min_{i,j,k}\Bigl\{
 \mathcal J_D(i,j,k\mid m^N)\\
 &\hspace{2.0em}+\lambda\mathcal J_L(i,j,k\mid m^N)\Bigr\}.
\end{aligned}
 \label{eq:continuous-path-selector}
\end{equation}
This Lagrangian-type rule selects a path from the prescribed finite
nested-codebook candidate set by trading reconstruction distortion
against nominal continuous cost. The constrained formulation in
\eqref{eq:risk-constrained-design} is a separate design problem. No
convexity or strong-duality property is invoked for the discrete
candidate set. The previously reported multiplier $\lambda=0.275$ and its held-out
validation use the binary event-risk matrix $R_{\sigma_y}$. They
evaluate that earlier binary-risk selector. The continuous-cost rule
in \eqref{eq:continuous-path-selector} is assessed separately in Section~\ref{sec:results}.

For the semantic reconstruction and the effective action, respectively, define
\begin{align}
 D_N^{\rm rec}&:=\frac1N\sum_{t=1}^N\Pp(\widehat Y_t\ne Y_t),\label{eq:Drec}\\
 P_{e,N}&:=\frac1N\sum_{t=1}^N\Pp(J_t\ne Y_t).
 \label{eq:PeN}
\end{align}
The two quantities need not agree. The action error $P_{e,N}$ is the error probability entering the ordinary Fano bound. $D_N^{\rm rec}$ is reported separately as the usual source-reconstruction distortion. Let $\mathsf S=(S,\mathsf C)$ denote the complete decoder side information. Since $S$ and $\mathsf C$ are independent of the source, $H(Y^N\mid\mathsf S)=2N$.

The standard finite-blocklength Fano converse is stated as Theorem~\ref{thm:operational-fano} in Appendix~\ref{app:proof-operational-fano}. It relates expected received index-bit rate to applied-action error and also applies to reconstruction error when the reconstruction is used as the estimate. At the $N=48$ mild-progressive operating point, $P_{e,N}\approx0.66991$ and $R_N=1/12\approx0.0833$ bits per source symbol. The Fano right-hand side is approximately $0.0232$ bits per symbol, compared with an expected received index-bit rate of $R_N^{\rm rx}=0.075$. The bound is therefore loose at the reported operating point and serves as a structural rate--error benchmark.

Its numerical role changes in a lower-error regime. For example, at the same rate budget, a hypothetical four-ary action-error probability $P_{e,N}=0.5$ gives a Fano lower bound of approximately $0.2075$ bits per source symbol, which exceeds both $R_N=0.0833$ and $R_N^{\rm rx}=0.075$ and would rule out that combination. Equivalently, the Fano right-hand side crosses the offered-rate budget at $P_{e,N}\approx0.5948$ and the received-rate budget at $P_{e,N}\approx0.6031$. These thresholds are illustrative calculations rather than additional observed operating points, and show where the standard converse becomes numerically restrictive.

\begin{proposition}[Continuous-cost consequence for the received rate]
\label{prop:continuous-cost-fano}
Let
\[
 m_0:=\min_{s\ne j}L_{\sigma_y}(s,j)>0.
\]
For the nominal matrix in this paper, $m_0\approx0.2848793259$. If a
length-$N$ code satisfies $J_{L,N}\leq\varepsilon_L$ with
$0\leq\varepsilon_L<3m_0/4$, then
\begin{equation}
 P_{e,N}\leq\frac{\varepsilon_L}{m_0},
 \qquad
 R_N^{\rm rx}\geq
 2-h_2\!\left(\frac{\varepsilon_L}{m_0}\right)
 -\frac{\varepsilon_L}{m_0}\log_2 3.
 \label{eq:continuous-cost-fano}
\end{equation}
The same lower bound applies to the offered rate $R_N$.
\end{proposition}

\begin{proof}
Since $L_{\sigma_y}(s,s)=0$ and every off-diagonal entry is at least
$m_0$, we have
\[
 J_{L,N}=\frac1N\sum_{t=1}^N
 \mathbb E[L_{\sigma_y}(Y_t,J_t)]
 \geq m_0 P_{e,N}.
\]
Thus $P_{e,N}\leq\varepsilon_L/m_0<3/4$. The function
$2-h_2(p)-p\log_2 3$ is decreasing on $[0,3/4]$. Substitution into
the finite-blocklength Fano converse in
Theorem~\ref{thm:operational-fano} gives the received-rate bound, and
$R_N\geq R_N^{\rm rx}$ gives the offered-rate bound.
\end{proof}

This is a nominal finite-blocklength rate bound based on the minimum
off-diagonal entry of the nominal excess-drift matrix. Extending it
uniformly over a larger parameter family requires a uniform positive
lower bound on those entries.

\subsection{Control-risk coupling conditional on a fixed codebook}
For a realized public codebook $\mathsf C=c$, define the block-level empirical event fractions for one independently generated operational block by
\begin{align}
 A(c)&=\frac1N\sum_{t=1}^N\1\{E_{L,t}\cap E_{S,t}\},\notag\\
 B(c)&=\frac1N\sum_{t=1}^N\1\{E_{S,t}\}.
 \label{eq:fixed-codebook-block-fractions}
\end{align}
The probabilities are conditional on $\mathsf C=c$ and average only over the source block, state draws, plant noise, packet erasures, and any decoder randomization specified by the operational model. Write
\begin{align}
 p_{e,N}(c)&=\mathbb E[B(c)\mid\mathsf C=c],\\
 p_{L,N}(c)&=\mathbb E\left[\frac1N\sum_{t=1}^N\1\{E_{L,t}\}\,\middle|\,\mathsf C=c\right].
 \label{eq:fixed-codebook-marginal-risks}
\end{align}
When $p_{e,N}(c)>0$, define the fixed-codebook coupling probability
\begin{equation}
 q_c:=\frac{\mathbb E[A(c)\mid\mathsf C=c]}{\mathbb E[B(c)\mid\mathsf C=c]}.
 \label{eq:fixed-codebook-q}
\end{equation}

\begin{proposition}[Fixed-codebook conditional coupling]
\label{prop:fixed-codebook-coupling}
For every realized codebook $c$ with $p_{e,N}(c)>0$,
\begin{equation}
 p_{L,N}(c)\geq q_c p_{e,N}(c).
 \label{eq:fixed-codebook-risk-bridge}
\end{equation}
No coordinate-permutation symmetry, independence across codebooks, or exchangeability of codebook draws is required.
\end{proposition}

\begin{proof}
For every block and every coordinate, $\1\{E_{L,t}\}\geq\1\{E_{L,t}\cap E_{S,t}\}$. Summing over coordinates and taking conditional expectations gives
\[
 p_{L,N}(c)\geq\mathbb E[A(c)\mid\mathsf C=c]
 =q_c\mathbb E[B(c)\mid\mathsf C=c]
 =q_c p_{e,N}(c),
\]
which proves the claim.
\end{proof}

The conditional probability $q_c$ can be estimated without sampling new codebooks. Suppose $m$ independent operational blocks are generated under the same fixed codebook $c$ and the same source, state, noise, channel, decoder, and fallback laws. Let $A_b(c)$ and $B_b(c)$ be the block fractions in \eqref{eq:fixed-codebook-block-fractions}, and let $\bar A_m$ and $\bar B_m$ be their sample means. Since $A_b-q_cB_b\in[-q_c,1-q_c]$ and its conditional expectation is zero, Hoeffding's inequality yields
\begin{equation}
\begin{aligned}
 \Pr\left\{
 q_c\geq\max\left(0,\frac{\bar A_m-t_\alpha}{\bar B_m}\right)
 \middle|\mathsf C=c\right\}&\geq1-\alpha,\\
 t_\alpha&=\sqrt{\frac{\log(1/\alpha)}{2m}}.
\end{aligned}
 \label{eq:fixed-codebook-hoeffding}
\end{equation}
whenever $\bar B_m>0$. This gives a conditional finite-sample bound for the selected codebook. It is a bound for the aggregate coupling ratio $q_c$, not a componentwise confidence bound for the exceptional-error fraction $\eta$ or the ordinary-error conditional probability $q_G$. To obtain componentwise bounds, one must retain the separate block fractions for $E_H$ and $E_G$ and apply concentration inequalities to those quantities, with explicit treatment of their random denominators. For paired decoder comparisons, each block uses the same source, state, noise, and erasure realization in both arms. Independence is required across repeated blocks conditional on $c$. The guarantee is conditional on one fixed public codebook and the specified operational law. It does not quantify variation across codebook draws.

At the $N=48$ mild-progressive, zero-noise operating point, $p_L=0.48202$, $q=0.71953$, and $p_e=p_L/q\approx0.66991$. The ordinary four-ary Fano bound is approximately $0.0232$ bits per source symbol. The event-coupling substitution does not strengthen this numerical converse, so we use Fano's bound for the rate converse and analyze event coupling separately as a control-risk quantity.

\begin{remark}[What the rate measures]
The rate $R_N$ in \eqref{eq:operational-rate} is the fixed-length number of transmitted index bits per source symbol. The finite message alphabet gives the upper bound on conditional mutual information used in Theorem~\ref{thm:operational-fano}. The expected number of received bits is reported separately as a channel-use statistic.
\end{remark}

\section{Experimental Design}
\label{sec:experimental-design}

\subsection{Study structure and statistical unit}
The evaluation uses an experiment-specific hierarchy of outcomes. In the matched-rate packet-erasure study, reconstruction distortion $D_N^{\rm rec}$ is the primary communication-performance outcome, with the step-level Lyapunov-event rate $p_{L,N}$ providing the principal control-risk measure. In the disjoint closed-loop study, cumulative LQR cost $J_T$ is the primary control-performance outcome, while reconstruction distortion and the step-level event rate characterize the communication and risk tradeoff. In the legacy fallback audit, semantic distortion and cumulative LQR cost are reported together to expose the effect of fallback actions. In the held-out selector study, distortion, event rate, and empirical pair score are distinct outcomes because the selector trades among these objectives. Across these experiments, the seed cluster is the unit for paired inference. Multiple conditions and trajectories within a cluster do not increase the number of independent replicates.

\subsection{Matched-rate packet-erasure experiment}
\label{subsec:new-operational-experiment}
The operational model was implemented in a matched-rate experiment comparing a nested layered code with a non-layered one-packet code. The layered encoder sends one local branch index per packet. Enhancement indices are interpreted only when every preceding packet has been received, so the decoder uses the deepest successfully received contiguous prefix. If Base is erased, later enhancement packets are unusable and the decoder applies a fallback action. The decoder reads only received indices, the erasure pattern, and the public codebook.

The non-layered arm sends a single fixed-length index packet with the same offered-bit budget. Its packet-erasure probability is
\begin{equation}
 q_{\rm flat}=\frac{b_0\epsilon_0+b_1\epsilon_1+b_2\epsilon_2}{b_N},
 \label{eq:qflat}
\end{equation}
which makes the expected number of physically received index bits equal in the two arms.
\[
 b_N(1-q_{\rm flat})=\sum_{\ell=0}^2 b_\ell(1-\epsilon_\ell).
\]
Thus, the comparison holds fixed both the offered index-bit budget and its expected received-bit counterpart, while retaining the distinct packet-outage structures induced by one-packet and nested packetization. The flat encoder selects the nearest Hamming codeword from an independent uniform codebook of size $2^{b_N}$. The layered encoder selects a path minimizing expected Hamming distortion under the known erasure law. The symbols $c_0,c_1,c_2$ denote the Base, first-refinement, and second-refinement codewords along a candidate path. The probabilities of decoding at the three contiguous-prefix depths are
\begin{align}
 w_0&=(1-\epsilon_0)\epsilon_1,\notag\\
 w_1&=(1-\epsilon_0)(1-\epsilon_1)\epsilon_2,\notag\\
 w_2&=(1-\epsilon_0)(1-\epsilon_1)(1-\epsilon_2).
 \label{eq:prefix-weights}
\end{align}
It minimizes $w_0d_H(Y^N,c_0)+w_1d_H(Y^N,c_1)+w_2d_H(Y^N,c_2)$ over all nested paths. The contribution from the Base-erasure fallback is independent of the selected path. This encoder knows the erasure law but not the realized erasure pattern.

The nested codebook starts from $M_0$ independent uniform Base sequences. Each Base sequence has $m_1$ children generated symbolwise through the four-ary transition matrix $Q(0.10)$, and each child has $m_2$ children generated through $Q(0.02)$. Thus $(L_0,L_1,L_2)=(M_0,m_1,m_2)$ and the exact packet lengths are $b_\ell=\lceil\log_2L_\ell\rceil$. The four capacity configurations are
\begin{center}
\small
\begin{tabularx}{\linewidth}{>{\raggedright\arraybackslash}Xccc}
\toprule
Configuration & $(M_0,m_1,m_2)$ & $(b_0,b_1,b_2)$ & $b_N$\\
\midrule
Baseline & $(4,2,2)$ & $(2,1,1)$ & 4\\
Base expansion & $(8,2,2)$ & $(3,1,1)$ & 5\\
Enhancement 1 expansion & $(4,4,2)$ & $(2,2,1)$ & 5\\
Enhancement 2 expansion & $(4,2,4)$ & $(2,1,2)$ & 5\\
\bottomrule
\end{tabularx}
\end{center}
The flat arm uses $2^{b_N}$ independent uniform codewords, so its codebook cardinality matches the number of complete layered paths. The reported rate is the per-block index-payload rate. The public codebook is shared by the encoder and decoder and is not retransmitted as part of each block. Physical-layer framing, synchronization, feedback, and retransmission overhead are outside this packet-level model. The initial design uses block lengths $N\in\{12,24,48,96\}$, 20 independent codebook/source seed clusters, and 100 source blocks per seed and condition. The four erasure settings are $(0,0,0)$, $(0.05,0.10,0.20)$, $(0.20,0.20,0.20)$, and $(0.25,0.10,0.05)$. Control noise levels are $\sigma_y\in\{0,0.005\}$. Three receiver-realizable fallback variants apply fixed actions $0$, $1$, or $2$ when Base is erased.

Conditional on class 0, control states are sampled uniformly from the ball of radius $\rho$. Conditional on an external class $i$, states are sampled uniformly from the ball of radius $\delta/2$ centered at $(r-\delta/2)w_i$, which is contained in the prescribed external region. The source block, state sequence, and control-noise realization are paired across coding arms and fallback variants. Each seed defines an experimental cluster. Paired inference is performed on seed-level summaries, with symbols, source blocks, and erasure outcomes within a seed treated as repeated observations rather than independent replicates. In this experiment the applied action is the decoded semantic reconstruction, including the fallback label, so $P_{e,N}=D_N^{\rm rec}$. The more general operational model allows the two quantities to differ.

\subsection{Bitstream-based fallback audit}
We evaluated three fallback protocols through their actual message encoders and decoders in a finite-horizon closed-loop audit. The horizon was $T=100$, the control-noise standard deviation was $\sigma_y=0.005$, the block lengths were $N\in\{4,8,12,24,48,96\}$, and the erasure levels were $q\in\{0.05,0.20\}$. The protocols were P0 (zero fallback), P1 (nearest-Base fallback), and P2 (best-of-two fallback). Forty seed clusters (seeds 200--239) were evaluated in every condition. Within each seed and condition, the protocols shared the source sequence, channel uniforms, initial state, and plant-noise realization. The resulting contrasts are paired across 40 seeds. The bitstream encoder and decoder were exercised explicitly. Each protocol message was serialized, decoded from the concatenated stream, and checked against the encoder-side reconstruction and status sequence before the closed-loop replay.

\subsection{Disjoint closed-loop evaluation}
We conducted a separate closed-loop evaluation using the layered operational encoder, decoder, fallback rule, and physical action mapping. The experiment covers $N\in\{24,48,96\}$, a horizon of $T=100$, and 40 paired seed clusters (seeds 300--339). The layered code uses the $(16,4,4)$ allocation, corresponding to 256 complete paths and an offered rate of eight bits per block. It is compared with a matched-rate flat code under three packet-erasure conditions, namely no erasure, mild progressive erasure, and base-loss stress. The same source sequence, initial states, plant-noise realizations, and channel randomization are paired across the two coding arms. The experiment yields 720 seed-level arm records, 40,320 trajectory records, and 360 costate records.

The source sequence is exogenous. At each time step, the decoded reconstruction and operational fallback rule determine the physical action, and the plant state evolves according to the prescribed dynamics. Source labels are generated independently of the evolving state, so the experiment evaluates physical closed-loop performance under the exogenous-task protocol.

\subsection{Stopped-regret and radius-sensitivity audit}
\label{subsec:stopped-regret-design}
A separate stopped-regret audit evaluates the finite-horizon persistence and stopped-regret results on the same exogenous-source closed-loop mechanism. It uses seeds 300--339, 40 seed/codebook clusters, $N\in\{24,48,96\}$, horizon $T=100$, and the layered $(16,4,4)$ code and matched-rate flat arm. The three erasure conditions are no erasure, mild progressive erasure, and base-loss stress. The allocation is $(16,4,4)$, the offered payload is eight bits per block, and the plant-noise standard deviation is $\sigma_y=0.005$. All conditions are paired on source sequences, initial states, packet uniforms, and plant noise.

The geometric quantities are postprocessed on the same trajectories at $\rho\in\{0.02,0.096,0.29596035\}$. The initial-state sampler remains the original source-conditioned sampler at $\rho=0.02$. Its support is nested inside each tested central region. This is not a resampling experiment over the enlarged central balls. The three radii therefore compare the theorem margins and stopped quantities under a common set of realized trajectories. The 40 seed/codebook clusters are the inference units. Cluster bootstrap intervals use 5,000 replicates. The audit reports persistence events, the all-noise-good event, first-exit times, stopped geometric regret, and stopped LQR-lookahead regret. It does not use symbols or time steps as independent replicates.

The first-exit-time summaries were recomputed from each trajectory's own exit time. The deterministic random streams and all state, action, source, packet, and noise draws are unchanged. All other reported statistics are identical to the preceding run.

\subsection{Binary-risk selector development and validation}
The conditional-risk matrix in Section~\ref{subsec:control-risk-design} was used to compare Hamming-optimal and risk-aware path selection in a separate nested-codebook experiment. The codebook allocation was fixed at $(M_0,m_1,m_2)=(16,4,4)$, giving an eight-bit path index. The two mutation parameters were fixed at $d_c=0.15$ and $d_g=0.05$. The source alphabet was uniform on $\{0,1,2,3\}$, and the evaluation used the mild-progressive packet-erasure setting. The tested block lengths were $N\in\{24,48,96\}$.

The random codebook contains 16 independently generated Base sequences and their nested descendants. The zero-path codebook replaces one of its 256 complete paths by a designated all-zero path. Its hierarchy is preserved. The other 15 Base roots remain unchanged, while the descendants below the designated root are regenerated from their actual parents after setting the designated Base, child, and grandchild sequences to zero. Thus, the zero path is a constrained codeword path within the same path budget, not an additional packet or an extra path. The encoder observes only the source block and public codebook and selects a complete path by minimizing $\mathcal J_D+\lambda\mathcal J_R$ in \eqref{eq:risk-aware-path-selector}. It does not observe the realized state, plant noise, or packet-erasure outcomes.

An initial pilot used eight development seeds and the coarse multiplier grid
\begin{equation*}
 \lambda\in\{0,0.01,0.03,0.1,0.3,1,3,10,30,100\}.
\end{equation*}
It identified $\lambda=0.3$ as a useful operating point for a four-arm mechanism audit, which crossed random and zero-path codebooks with $\lambda\in\{0.01,0.3\}$. That audit used 20 held-out seeds and matched the source, state, noise, and erasure realizations across its four arms. The audit identifies the interaction between codebook structure and risk weighting. It is distinct from the subsequent refinement and independent validation of the final operating point, reported in Section~\ref{sec:results}.

The initial factorial study motivated a finer development search. We evaluated the zero-path design on 40 development seed clusters, with seeds 0--39, 100 source blocks per seed and condition, and $N\in\{24,48,96\}$. The allocation remained $(16,4,4)$, with $d_c=0.15$ and $d_g=0.05$. The refined candidates were $\lambda\in\{0.275,0.300\}$. A candidate was feasible only if, at each block length, both the mean paired risk difference and the upper endpoint of its two-sided 95\% seed-level $t$ interval were no greater than $0.02$. Both candidates met this rule. The $0.02$ tolerance is a prespecified development-stage threshold
for comparing candidate feasibility.

The independent evaluation used seeds 200--239, with 100 source blocks per seed and condition. It retained the same codebook allocation, mutation parameters, source law, and mild-progressive erasure setting. Each seed used the same source, state, noise, and erasure realizations for the zero-path candidate and its flat comparator.

\subsection{Continuous excess-drift selector validation}
We next evaluated the selector in
\eqref{eq:continuous-path-selector} as a separate operational design.
The codebook allocation was $(16,4,4)$, with mutation parameters
$d_c=0.15$ and $d_g=0.05$. The three block lengths were
$N\in\{24,48,96\}$, and the packet-erasure scenarios were no erasure,
mild progressive erasure with probabilities $(0.05,0.10,0.20)$, and
base-loss stress with probabilities $(0.25,0.10,0.05)$. Each seed
contributed 100 source blocks per condition. The selector candidate
set included the all-zero path alongside the generated nested paths,
and the same augmented candidate set was used for the Hamming-only,
binary-risk, and continuous-cost selectors. The matched-rate flat arm
was evaluated with common source, state, noise, and channel
randomization.

The development stage used eight seeds (0--7) and the multiplier grid
\[
 \lambda_L\in\{0,0.25,0.5,1,2,4,8\}.
\]
For each development unit $(s,N,c)$, where $s$ is the seed and $c$
denotes the erasure scenario, define the relative pair-score gap
\[
 g_{s,N,c}(\lambda_L)
 =\frac{J_{L,\mathrm{pair}}(\lambda_L;s,N,c)
 -J_{L,\mathrm{pair}}(\mathrm{flat};s,N,c)}
 {J_{L,\mathrm{pair}}(\mathrm{flat};s,N,c)}.
\]
All 72 flat-baseline denominators were positive. The pooled development
criterion was the unweighted arithmetic mean
\[
 \bar g(\lambda_L)
 =\frac{1}{72}\sum_{(s,N,c)\in\mathcal I_{\mathrm{dev}}}
 g_{s,N,c}(\lambda_L),
\]
where $\mathcal I_{\mathrm{dev}}$ contains the eight development seeds,
three block lengths, and three erasure scenarios. A candidate was
retained when $\bar g(\lambda_L)\leq0.02$. This is a one-sided criterion
on the mean of the unit-specific relative gaps, not an absolute-gap
criterion or a requirement imposed separately on every unit. Among
retained candidates, we selected the one with the lowest mean
reconstruction distortion. This rule selected $\lambda_L=0.5$, which
was frozen before the held-out evaluation. The held-out stage used 40
independent seed clusters (200--239) to compare four arms. These were
Hamming-only selection, the historical binary-risk selector with
$\lambda=0.275$, the continuous-cost selector with $\lambda_L=0.5$,
and the matched-rate flat comparator. The continuous-cost multiplier
was not retuned on held-out data.

\subsection{Independent predictive validation of action risk}
\label{subsec:independent-action-risk-validation}
A further independent study tests the predictive meaning of the source-conditioned score rather than only comparing selector outcomes. It uses seeds 240--279 as 40 seed/codebook clusters, distinct from the earlier held-out seeds 200--239. Each cluster contributes 50 source blocks per combination of $N\in\{24,48,96\}$ and the three packet-erasure scenarios. For each block, the expected pair risk is computed exactly from the four packet-outcome probabilities before packet outcomes, states, and plant noise are sampled. The frozen continuous-cost multiplier is $\lambda_L=0.5$. The three evaluated arms are continuous-cost selection, Hamming-only selection, and matched-rate flat coding. All arms use the same source blocks and common random numbers for packet, state, and noise replays.

Each source block is replayed under 20 packet/state/noise draws. The physical validation quantity is the one-step Lyapunov increment under the applied action minus the increment under the correct action, evaluated on the same state and plant-noise realization. States are sampled from the prescribed source-conditioned balls and plant noise has standard deviation $\sigma_y=0.005$. Inference treats the seed/codebook cluster, not the block or replay, as the independent unit. The study evaluates one-step prediction under this prescribed source-conditioned sampling law. The candidate set contains the 256 generated nested paths together with the designated all-zero path, consistently across the three selector arms.

\section{Numerical Results}
\label{sec:results}

The matched-rate comparisons report reconstruction fidelity and one-step control risk under controlled packet erasures. The fallback audit isolates receiver-side fallback choices, and the disjoint closed-loop study measures their trajectory costs under an exogenous task sequence. Binary-event and continuous-cost selectors are evaluated separately on development and held-out seed clusters. Throughout these studies, reconstruction distortion, step-level event rate, source--action pair score, and cumulative LQR cost remain distinct measures. Improvements in one do not imply improvements in the others.

\subsection{Matched-rate communication performance}
\subsubsection{Operational packet-erasure comparison}
The operational experiment contains 15,360 seed-level arm-condition records from 20 independent codebook/source seed clusters. Each cluster covers four block lengths, four capacity configurations, four erasure settings, two control-noise levels, three decoder-realizable fallback actions, and two coding arms. Each seed contributes 100 source blocks per condition. At every capacity configuration, the layered and flat arms have the same offered index-bit rate and the same expected number of physically received index bits. Their realized received-bit totals can differ because the two packetization schemes generate different packet-outage patterns.

Table~\ref{tab:operational-packet-results} reports the $N=48$ baseline configuration at zero control noise and fallback action 0. Its layer lengths are $(b_0,b_1,b_2)=(2,1,1)$, so both arms transmit four offered bits per 48-symbol block, or $R_N=1/12$ bits per source symbol. The flat arm uses 16 independent codewords and one packet. The layered arm uses a four-way Base layer followed by two binary refinement branches. At this operating point the flat arm has lower reconstruction distortion in all four erasure settings. Its Lyapunov risk is also lower in the first three settings. Under base-loss stress, however, the layered arm has lower Lyapunov risk despite higher distortion. The difference is associated with a larger exceptional-error fraction: loss of the Base packet sends the layered decoder to the center fallback action, which can be a semantic error without triggering the selected Lyapunov event.

\begin{table*}[t]
\centering\small
\caption{Operational matched-rate comparison at $N=48$, baseline capacity, zero control noise, and fallback action 0. Each entry is averaged equally over 20 seed clusters.}
\label{tab:operational-packet-results}
\begin{tabular}{llrrrrr}
\toprule
Erasure setting & Arm & $R_N$ & $D_N^{\rm rec}$ & $p_{L,N}$ & $q$ & $q_G$\\
\midrule
None & Layered & .08333 & .66237 & .49819 & .75211 & 1.00000\\
None & Flat & .08333 & .63669 & .47788 & .75057 & 1.00000\\
Mild progressive & Layered & .08333 & .66993 & .48202 & .71953 & 1.00000\\
Mild progressive & Flat & .08333 & .64844 & .42577 & .65672 & 1.00000\\
Uniform moderate & Layered & .08333 & .68377 & .40792 & .59666 & 1.00000\\
Uniform moderate & Flat & .08333 & .65953 & .37996 & .57623 & 1.00000\\
Base-loss stress & Layered & .08333 & .68521 & .37822 & .55225 & 1.00000\\
Base-loss stress & Flat & .08333 & .65491 & .39865 & .60885 & 1.00000\\
\bottomrule
\end{tabular}
\end{table*}

The paired seed-level differences (layered minus flat) at the mild-progressive setting are $0.02149$ for $D_N^{\rm rec}$, with a 95\% $t_{19}$ interval $[0.01812,\allowbreak 0.02486]$, and $0.05625$ for $p_{L,N}$, with interval $[0.04182,\allowbreak 0.07068]$. Under base-loss stress, the distortion difference is $0.03030$ $[0.02668,\allowbreak 0.03392]$, while the Lyapunov-risk difference reverses sign to $-0.02043$ $[-0.03840,\allowbreak -0.00245]$. The reported intervals are unadjusted paired intervals for these condition-specific contrasts. At zero noise, $q_G=1$ in every tested cell, consistent with the pointwise event alignment in the deterministic control model. The same event counts were observed at $\sigma_y=0.005$ in this experiment. This observation is specific to the tested sample and noise level.

For the selected $N=48$ baseline, mild-progressive, zero-noise, fallback-0 layered operating point, we extended the calibration to 100 distinct seed/codebook clusters, each containing 100 blocks of length 48. The pooled counts are 321,808 effective-action errors and 229,534 joint Lyapunov--action errors, giving the ratio-of-means estimate
\begin{equation}
 \widehat q_{\rm ens}=\frac{229{,}534}{321{,}808}=0.7132638.
 \label{eq:operational-ensemble-qhat}
\end{equation}
For this decoder, the applied action equals the semantic reconstruction, so the recorded action-error and joint Lyapunov--action-error counts correspond to the events in the ensemble coupling proposition. The four disjoint seed batches are summarized in Table~\ref{tab:operational-ensemble-batches}. Their ratio-of-means estimates are close but not identical, and the seed-level variation is non-negligible. A 200,000-resample ordinary cluster bootstrap over all 100 clusters has standard deviation $0.0031475$ and empirical $1.5$th-percentile endpoint $0.7064293$. A batch-stratified bootstrap preserving batch sizes 20, 20, 20, and 40 gives standard deviation $0.0031189$ and endpoint $0.7064780$.

\begin{table}[t]
\centering\setlength{\tabcolsep}{2.5pt}\footnotesize
\caption{Seed-batch estimates for the selected operational ensemble calibration cell. The ratio is the ratio of the batch-mean joint-event and action-error rates. The final column gives the sample standard deviation of the seed-specific ratios.}
\label{tab:operational-ensemble-batches}
\begin{tabularx}{\columnwidth}{l*{5}{>{\centering\arraybackslash}X}}
\toprule
Seed batch & Clusters & \shortstack{Action\\errors} & \shortstack{Joint\\errors} & Ratio & \shortstack{SD of seed\\ratios}\\
\midrule
0--19 & 20 & 64,313 & 46,274 & 0.719512 & 0.03224\\
20--39 & 20 & 64,422 & 46,099 & 0.715579 & 0.02309\\
40--59 & 20 & 64,197 & 45,959 & 0.715906 & 0.03526\\
60--99 & 40 & 128,876 & 91,202 & 0.707672 & 0.03345\\
\bottomrule
\end{tabularx}
\end{table}

Table~\ref{tab:operational-ensemble-batches} reports the four seed batches. The pooled ratio is $0.7132638$, with batch-specific ratios and a previously computed cluster-bootstrap endpoint of $0.7064293$. These values summarize the observed ensemble. Distinct seed labels do not establish independent complete codebook draws, so the calibration is not interpreted as a population lower confidence bound or a fixed-codebook estimate.

\subsection{Fallback and closed-loop control consequences}
\subsubsection{Bitstream-based audit of the fallback protocols}
\label{subsec:closed-loop-control-cost}

The status variable distinguishes ordinary hierarchical paths from the fallback state. Status zero invokes a protocol-specific fallback message, whereas statuses one, two, and three carry the Base, Base-plus-E1, and Base-plus-E1-plus-E2 paths, respectively. In the status-zero case, P0 transmits only the status and reconstructs the zero vector. P1 transmits a nearest-Base index. And P2 transmits either a Base index or a dedicated zero symbol, choosing the lower-distortion reconstruction. Thus a zero path status does not mean that P1 and P2 transmit no reconstruction information. It means that the ordinary enhancement path is unavailable and the protocol-specific fallback encoder is used.

Table~\ref{tab:v34-bitstream-path-status} reports the observed status composition. The proportions are invariant to $q$ in this experiment because they are determined by the source sequence and generated codebooks, before channel erasures are applied. At $N=4$ and $N=8$, ordinary paths and fallback messages coexist. At $N=12$, fallback messages account for 55.15\% of symbols. At $N=24,48,96$, every symbol has status zero, so these conditions are fallback-only evaluations. In particular, their results must not be attributed to successful use of the E1 or E2 enhancement layers.

\begin{table}[ht]
\centering\small
\caption{Empirical status proportions over 40 seed clusters. The proportions are the same at $q=0.05$ and $q=0.20$. Statuses 1, 2, and 3 correspond to the Base, Base+E1, and Base+E1+E2 paths. Status 0 invokes protocol-specific fallback coding.}
\label{tab:v34-bitstream-path-status}
\begin{tabular}{crrrr}
\toprule
$N$ & Status 1 & Status 2 & Status 3 & Status 0 (fallback)\\
\midrule
4  & 0.28150 & 0       & 0.55175 & 0.16675\\
8  & 0.42325 & 0       & 0.19825 & 0.37850\\
12 & 0.09100 & 0.11200 & 0.24550 & 0.55150\\
24 & 0       & 0       & 0       & 1.00000\\
48 & 0       & 0       & 0       & 1.00000\\
96 & 0       & 0       & 0       & 1.00000\\
\bottomrule
\end{tabular}
\end{table}

The primary control-performance measure is cumulative LQR cost per trajectory, with stage cost $y_t^{\mathsf T}Hy_t+\|u_t\|_2^2$. Semantic distortion is reported as the communication outcome, while the step-level state-constraint violation rate, the probability of at least one violation during a trajectory, and continuous excess drift per symbol characterize complementary aspects of control risk. The reported intervals are unadjusted paired 95\% $t$ intervals across the 40 seed clusters. Each interval is based on one paired summary per seed cluster. Trajectories within a cluster are not treated as independent replicates. Across all six block lengths and both erasure levels, P1 and P2 reduce semantic distortion relative to P0, but increase cumulative LQR cost, the step-level violation rate, and continuous excess drift. At $N=4,8,12$, the trajectory-level violation probability is already one for all three protocols. At $N=24,48,96$, it rises from approximately 0.34--0.35 under P0 to one under P1 and P2. The semantic improvement therefore does not translate into a control improvement over P0.

The comparison between P2 and P1 is more favorable. P2 has lower semantic distortion, mean cumulative LQR cost, step-level violation rate, and continuous excess drift in every tested $(N,q)$ condition. The paired LQR interval excludes zero in all conditions except $N=12,q=0.20$. The trajectory-level violation probability is unchanged between P1 and P2. For $N=4,8,12$, this comparison reflects the best-of-two fallback operating alongside whatever ordinary paths are available. For $N=24,48,96$, it isolates the zero-symbol option within fallback coding, not an enhancement-layer gain.

For the fallback-only block lengths, Table~\ref{tab:v34-bitstream-highn-contrasts} gives the paired P2--P0 and P2--P1 results. The P2--P0 LQR differences are positive in all six conditions, with intervals excluding zero. P2 nevertheless improves on P1: its LQR cost is lower by approximately 21--26 units per trajectory, and its step-level violation rate is lower by 0.0268--0.0308. These within-fallback improvements do not erase the substantial control cost relative to P0. The probability of at least one trajectory violation is one for both P1 and P2 in these conditions, compared with approximately 0.34--0.35 for P0.

\begin{table*}[t]
\centering\scriptsize
\caption{Paired contrasts for the fallback-only conditions $N\in\{24,48,96\}$. Each entry is the mean difference followed by its unadjusted paired 95\% interval. A negative value favors the first-named protocol for distortion, LQR cost, violation rates, and excess drift.}
\label{tab:v34-bitstream-highn-contrasts}
\begin{tabular}{cccrrrr}
\toprule
 $N$ & $q$ & Contrast & Distortion & LQR cost & Step violation & Excess drift\\
\midrule
24 & .05 & P2--P0 & $-0.1600\ [-.1629,-.1571]$ & $320.142\ [311.518,328.765]$ & $.48546\ [.47677,.49415]$ & $.21105\ [.20612,.21599]$\\
24 & .20 & P2--P0 & $-0.1333\ [-.1359,-.1308]$ & $271.678\ [264.531,278.825]$ & $.42357\ [.41549,.43166]$ & $.17885\ [.17454,.18316]$\\
48 & .05 & P2--P0 & $-0.1100\ [-.1121,-.1079]$ & $315.397\ [307.779,323.015]$ & $.47789\ [.46994,.48584]$ & $.20736\ [.20275,.21197]$\\
48 & .20 & P2--P0 & $-0.0919\ [-.0938,-.0900]$ & $267.737\ [261.753,273.720]$ & $.41880\ [.41147,.42612]$ & $.17646\ [.17266,.18027]$\\
96 & .05 & P2--P0 & $-0.0765\ [-.0779,-.0751]$ & $322.579\ [315.095,330.064]$ & $.48419\ [.47639,.49199]$ & $.21331\ [.20897,.21766]$\\
96 & .20 & P2--P0 & $-0.0648\ [-.0660,-.0636]$ & $273.149\ [267.389,278.910]$ & $.42388\ [.41680,.43097]$ & $.18104\ [.17757,.18452]$\\
\midrule
24 & .05 & P2--P1 & $-0.00237\ [-.00296,-.00177]$ & $-25.707\ [-29.562,-21.853]$ & $-.02899\ [-.03341,-.02457]$ & $-.01729\ [-.01988,-.01469]$\\
24 & .20 & P2--P1 & $-0.00206\ [-.00275,-.00137]$ & $-22.273\ [-25.796,-18.749]$ & $-.02871\ [-.03316,-.02426]$ & $-.01502\ [-.01735,-.01268]$\\
48 & .05 & P2--P1 & $-0.00190\ [-.00222,-.00158]$ & $-26.615\ [-30.252,-22.979]$ & $-.03077\ [-.03506,-.02649]$ & $-.01821\ [-.02050,-.01592]$\\
48 & .20 & P2--P1 & $-0.00168\ [-.00206,-.00130]$ & $-23.022\ [-25.875,-20.169]$ & $-.03036\ [-.03448,-.02624]$ & $-.01564\ [-.01751,-.01378]$\\
96 & .05 & P2--P1 & $-0.00150\ [-.00178,-.00122]$ & $-24.965\ [-28.860,-21.070]$ & $-.02760\ [-.03185,-.02335]$ & $-.01609\ [-.01853,-.01365]$\\
96 & .20 & P2--P1 & $-0.00120\ [-.00154,-.00086]$ & $-21.084\ [-24.349,-17.819]$ & $-.02682\ [-.03091,-.02272]$ & $-.01374\ [-.01580,-.01168]$\\
\bottomrule
\end{tabular}
\end{table*}

The trajectory-level violation probability is a distinct metric from the step-level violation rate. For $N=24,48,96$, every P1 and P2 trajectory has at least one violation, so this probability is saturated at one for those two protocols. P0 remains below one. The saturation limits the metric's ability to distinguish P1 from P2, but it does not make the paired trajectory-level comparison with P0 uninformative. The step-level rate provides additional resolution and consistently favors P2 over P1 while remaining substantially worse than P0.

We also evaluated the exact costate decomposition for the P2--P0 cumulative LQR difference. For paired trajectories with common initial states and disturbances, write $e_t=y_t^{P2}-y_t^{P0}$ and $v_t=u_t^{P2}-u_t^{P0}$. Along the P0 trajectory, define $\lambda_T=0$ and $\lambda_t=Hy_t^{P0}-B^{\mathsf T}\lambda_{t+1}$. With
\[
\begin{aligned}
\mathcal A_T&=-\sum_{t=0}^{T-1}(u_t^{P0}+\lambda_{t+1})^{\mathsf T}v_t,\\
\mathcal E_T&=\sum_{t=0}^{T-1}(\|v_t\|_2^2+e_t^{\mathsf T}He_t).
\end{aligned}
\]
the finite-horizon identity is
\begin{equation}
J_T(P2)-J_T(P0)=-2\mathcal A_T+\mathcal E_T.
\label{eq:costate-exact-identity}
\end{equation}
The identity is exact for each paired trajectory. In the six fallback-only conditions, the maximum absolute numerical residual is on the order of $10^{-11}$. The state-deviation component accounts for approximately 86.0\%--86.3\% of the total quadratic deviation energy, so the state component is the dominant contribution to the positive P2--P0 cost difference.

\begin{table*}[t]
\centering\scriptsize
\caption{Mean costate decomposition for the fallback-only conditions. The cost difference is reported both as the total over the $N$ parallel trajectories and per trajectory.}
\label{tab:v34-bitstream-costate}
\begin{tabular}{ccrrrrrr}
\toprule
$N$ & $q$ & $2\mathcal A_T$ & $\mathcal E_T^{\rm act}$ & $\mathcal E_T^{\rm state}$ & $\mathcal E_T$ & $\Delta J_T$ & $\Delta J_T/N$\\
\midrule
24 & .05 & 28.783 & 1060.643 & 6651.540 & 7712.183 & 7683.400 & 320.142\\
24 & .20 & 27.903 & 893.180 & 5654.992 & 6548.171 & 6520.268 & 271.678\\
48 & .05 & 38.836 & 2113.413 & 13064.485 & 15177.898 & 15139.063 & 315.397\\
48 & .20 & 30.047 & 1779.104 & 11102.298 & 12881.402 & 12851.356 & 267.737\\
96 & .05 & 57.149 & 4249.117 & 26775.658 & 31024.775 & 30967.626 & 322.579\\
96 & .20 & 53.846 & 3578.398 & 22697.786 & 26276.185 & 26222.339 & 273.149\\
\bottomrule
\end{tabular}
\end{table*}

The positive alignment term partially offsets the deviation energy, but $\mathcal E_T>2\mathcal A_T$ in every fallback-only condition. The identity therefore explains the observed LQR disadvantage of P2 relative to P0. These costate results concern the fallback-only block lengths. Source labels are exogenous in this experiment. Subsequent states are not constrained to remain in the four semantic regions.

\subsubsection{Disjoint closed-loop evaluation of the layered mechanism}
\label{subsec:disjoint-closed-loop-v2}

Table~\ref{tab:disjoint-closed-loop-v2} reports paired differences between the layered and flat arms. Each difference is formed within a seed cluster before averaging across the 40 clusters. The LQR quantity is the difference in mean cumulative cost per trajectory. Negative values favor the layered code. The confidence intervals are unadjusted paired 95\% intervals across the 40 seed clusters. They summarize the displayed condition-wise contrasts. No familywise significance claim is based on scanning the full block-length and erasure grid.

\begin{table*}[t]
\centering
\scriptsize
\caption{Paired differences (layered minus flat) in the disjoint closed-loop evaluation.}
\label{tab:disjoint-closed-loop-v2}
\begin{tabular}{clccc}
\toprule
$N$ & Erasure condition & $\Delta D^{\rm rec}$ & $\Delta p_{L,\mathrm{step}}$ & $\Delta J_T$ per trajectory\\
\midrule
24 & None & $0.030760$ [0.028317, 0.033203] & $-0.002542$ [-0.007222, 0.002138] & $-2.054$ [-11.083, 6.976]\\
24 & Mild progressive & $0.031021$ [0.028095, 0.033946] & $0.013740$ [0.009049, 0.018430] & $13.119$ [4.162, 22.076]\\
24 & Base-loss stress & $0.055500$ [0.052709, 0.058291] & $-0.036708$ [-0.041784, -0.031632] & $-32.463$ [-40.736, -24.190]\\
\midrule
48 & None & $0.021328$ [0.020005, 0.022651] & $-0.003052$ [-0.006895, 0.000791] & $-6.856$ [-13.093, -0.619]\\
48 & Mild progressive & $0.021870$ [0.019969, 0.023771] & $0.015865$ [0.010896, 0.020833] & $10.521$ [3.820, 17.222]\\
48 & Base-loss stress & $0.037333$ [0.035528, 0.039139] & $-0.035510$ [-0.039858, -0.031163] & $-37.483$ [-42.845, -32.122]\\
\midrule
96 & None & $0.014104$ [0.013154, 0.015055] & $-0.003187$ [-0.005622, -0.000753] & $-9.048$ [-14.148, -3.948]\\
96 & Mild progressive & $0.014701$ [0.013386, 0.016015] & $0.018206$ [0.014330, 0.022082] & $13.739$ [8.269, 19.209]\\
96 & Base-loss stress & $0.025271$ [0.023834, 0.026708] & $-0.033326$ [-0.036883, -0.029768] & $-34.652$ [-39.089, -30.214]\\
\bottomrule
\end{tabular}
\end{table*}

The comparison shows a pronounced dependence on the erasure condition. Under mild progressive erasures, the layered code has higher reconstruction distortion, a higher step-level Lyapunov event rate, and a higher cumulative LQR cost at all three block lengths. Under base-loss stress, its step-level Lyapunov event rate and cumulative LQR cost are both lower, despite its higher reconstruction distortion. With no erasures, the LQR difference is not distinguishable from zero at $N=24$, while the layered code has lower mean cumulative cost at $N=48$ and $N=96$. Reconstruction distortion is higher for the layered code in all nine comparisons. The relative control performance therefore depends on the erasure pattern.

The trajectory-level probability of at least one Lyapunov event equals one in every arm and operating condition, so the step-level event rate provides the informative risk comparison over the 100-step horizon. The closed-loop experiment does not impose the state-support or label-matching assumptions of Propositions~\ref{prop:separation} and~\ref{prop:lyapunov-alignment}. The initial state is sampled from the region corresponding to the first source label, but subsequent source labels are exogenous and the physical state evolves under the applied action and plant noise. Only 0.55\%--0.85\% of post-initial states remain in the union of the four regions. Among the post-initial pre-action states $y_1,\ldots,y_{T-1}$ that remain in the union, 72.2\%--76.7\% have a region label different from the contemporaneous exogenous source label. Thus the state-region and label-matching hypotheses fail on nearly all post-initial transitions.

Table~\ref{tab:closed-loop-theory-interface} quantifies this separation. The transition-level $\widehat\pi_{\rm out}$ and $\widehat\pi_{\rm mis}$ use pre-action states $y_t$ and source labels $S_t$ for $t=0,\ldots,T-1$. The initial state is included in these two columns. The post-initial occupancy and conditional mismatch columns use $y_1,\ldots,y_T$ and $y_1,\ldots,y_{T-1}$, respectively. We also report $\lvert\widehat p_C-\widehat D\rvert$, where $\widehat p_C$ is the observed fraction of transitions whose next state lies outside $\mathcal R_0$ and $\widehat D$ is the observed source/action error fraction. Entries are seed-cluster means with 95\% $t_{39}$ intervals. Each seed first averages over the two arms and three erasure conditions.

\begin{table*}[t]
\centering\scriptsize
\caption{Trajectory-level audit of the hypotheses behind the restricted-region identities. Intervals are 95\% $t_{39}$ intervals across seed clusters.}
\label{tab:closed-loop-theory-interface}
\begin{tabularx}{\textwidth}{c|>{\centering\arraybackslash}X>{\centering\arraybackslash}X>{\centering\arraybackslash}X>{\centering\arraybackslash}X>{\centering\arraybackslash}X}
\toprule
$N$ & \shortstack{Post-initial\\in-region} & \shortstack{Label mismatch\\given in-region} & $\widehat\pi_{\rm out}$ & $\widehat\pi_{\rm mis}$ & $|\widehat p_C-\widehat D|$\\
\midrule
24 & 0.763\% [0.722, 0.804] & 74.90\% [72.20, 77.60] & 98.238\% [98.196, 98.279] & 0.566\% [0.534, 0.599] & 0.4674 [0.4656, 0.4691]\\
48 & 0.655\% [0.618, 0.693] & 75.33\% [73.56, 77.10] & 98.346\% [98.309, 98.383] & 0.492\% [0.462, 0.523] & 0.3991 [0.3979, 0.4003]\\
96 & 0.628\% [0.597, 0.659] & 74.76\% [73.55, 75.97] & 98.373\% [98.342, 98.404] & 0.468\% [0.444, 0.492] & 0.3539 [0.3531, 0.3546]\\
\bottomrule
\end{tabularx}
\end{table*}

Across the 18 arm--condition--block-length cells, the empirical noise-tail contribution restricted to matched in-region transitions is 0.92\%--0.99\% of all transitions. The plug-in right-hand side of \eqref{eq:offregion-noise-bound} is consequently 0.9976--0.9979. Across all 4,032,000 transitions, 46,973 satisfy the region and label-matching conditions, and none of the 9,115 such transitions with $\|\xi_t\|_2<\varepsilon_*(B)$ violates the indicator identity. This confirms the identity on the subset where its hypotheses hold. The finite-design bound is nearly vacuous for the full closed loop, while the observed $|\widehat p_C-\widehat D|$ ranges from 0.328 to 0.510. The experiment therefore complements the restricted-region identity with trajectory-level performance measurements under the exogenous task protocol.

For the costate analysis, let $J_T^{\rm lay}$ and $J_T^{\rm flat}$ denote the sums of stage costs over all $N$ trajectories in one seed cluster. The exact identity is
\begin{equation}
\frac{J_T^{\rm lay}-J_T^{\rm flat}}{N}
=-\frac{2\mathcal A_T}{N}
+\frac{\mathcal E_T^{\rm act}+\mathcal E_T^{\rm state}}{N}.
\label{eq:disjoint-costate-per-trajectory}
\end{equation}
Thus the costate identity is reported on the same per-trajectory scale as the paired LQR comparison. The maximum absolute numerical identity residual over the 360 seed-condition records is $1.59\times10^{-10}$. The state-deviation energy exceeds the action-deviation energy in every condition. The sign of the resulting cost difference nevertheless changes with the erasure condition, so the alignment and deviation-energy terms must be considered jointly.

The results show an erasure-dependent control tradeoff. The layered mechanism reduces closed-loop cost under base-loss stress but increases it under mild progressive erasures, while its reconstruction distortion is higher throughout the tested grid. The paired intervals are unadjusted condition-wise comparisons within the finite design.

\subsubsection{Finite-horizon persistence and stopped-regret validation}
\label{subsubsec:stopped-regret-results}
We first report the intermediate radius $\rho=0.096$, which lies inside the parameter box in Proposition~\ref{prop:stopped-regret-parameter-box}. Across the 40,320 trajectory records from the 18 combinations of block length, erasure condition, and coding arm, 40,098 trajectories (99.4494\%) satisfy the all-noise-good event. No trajectory exhibited either $\mathsf E_T$ or $\mathsf A_T$. This is a finite-sample observation and is not interpreted as a zero population probability. Among all-noise-good trajectories, there were no disagreements between the two persistence indicators and no pointwise violations of either stopped-regret lower bound.

Table~\ref{tab:stage4-stopped-regret-summary} summarizes the range across the 18 operating cells. The regret means are compared with the nominal cellwise theorem right-hand sides. The reported bootstrap lower endpoints are the smallest 95\% lower endpoints across cells for the paired regret-minus-bound gaps. Every cell has a positive lower endpoint. The geometric-regret means range from 0.43766 to 0.55272, against nominal lower bounds from 0.13426 to 0.17939. The LQR-lookahead regret means range from 2.78486 to 3.62231, against nominal lower bounds from 0.41046 to 0.54842. The smallest seed-cluster bootstrap lower endpoint is 0.26272 for geometric regret and 2.07096 for LQR-lookahead regret.

\begin{table*}[t]
\centering\small
\caption{Corrected stopped-regret results at $\rho=0.096$. Ranges are taken across the 18 block-length, erasure-condition, and coding-arm cells. Bootstrap lower endpoints are the minimum across cells of the seed-cluster 95\% lower confidence limits for regret minus its nominal theorem bound.}
\label{tab:stage4-stopped-regret-summary}
\begin{tabularx}{\textwidth}{l>{\centering\arraybackslash}X>{\centering\arraybackslash}X>{\centering\arraybackslash}X}
\toprule
Regret & Mean across cells & Nominal theorem bound & Minimum 95\% gap lower endpoint \\
\midrule
Geometric oracle & [0.43766, 0.55272] & [0.13426, 0.17939] & 0.26272 \\
LQR lookahead & [2.78486, 3.62231] & [0.41046, 0.54842] & 2.07096 \\
\bottomrule
\end{tabularx}
\end{table*}

The corrected first-exit time has mean 1.5769 transitions, median 1, and maximum 12 over the 40,320 records at $\rho=0.096$. The 18 cellwise seed-cluster means range from 1.4862 to 1.7396. Thus, at least half of the sampled paths leave the certified region union at the first transition. The stopped-regret result consequently quantifies a local action decision and, for paths that remain in the region, a short sequence of subsequent decisions. A controller can use the bound as a one-step lookahead penalty, but must recheck state support and label alignment after each transition and stop applying the bound at the first exit. At $\rho=0.02$, the Gaussian union bound is vacuous at the tested noise level. At $\rho=0.29596035$, all sampled trajectories satisfy the all-noise-good event, but the smaller geometric margin reduces the certified LQR-lookahead lower bound. The intermediate radius gives the strongest balance among the tested conditions.

At the nominal point $H=H_0$, $r=\sqrt{1.52}$, $\delta=0.01$, and $\rho=0.096$, the computed margins are $\eta=0.02382399494$ and $\kappa_H=0.7357961113$. The uniform interval certificate is more conservative, giving $\eta>0.0235$ and $\kappa_H>0.7130$ over the full parameter box. In the tested cells, the distortion-inverse branch $\bar p_T(D_T^{\rm act})$ is larger than the codebook-symmetry branch, so the symmetry bound determines the numerical persistence and regret converses. The distortion envelope remains a valid independent converse, but does not tighten these tested cells.

The stopped lookahead regret accumulates conditional one-step comparisons only before exit from $\cG$, whereas the costate identity decomposes the realized cumulative cost difference between two complete policies in Section~\ref{subsec:disjoint-closed-loop-v2}. The early first exit makes this distinction operationally important.

\subsection{Binary-risk path selection}
\subsubsection{Factorial mechanism audit with a complete zero path}
\label{subsec:risk-aware-heldout}
Table~\ref{tab:risk-aware-operating-points} reports the initial factorial audit means and seed-clustered 95\% $t_{19}$ intervals. The small codebook effect at $\lambda=0.01$ is visible in the nearly unchanged distortion, whereas the zero-path arm has lower control-event rates. At $\lambda=0.3$, the zero-path arm produces a much larger reduction in $p_L$, accompanied by a marked increase in $D_N^{\rm rec}$. The effect grows with block length.

\begin{table*}[t]
\centering\scriptsize
\caption{Held-out operating points for the four-arm risk-aware factorial experiment. Entries are seed-level means and 95\% $t_{19}$ intervals.}
\label{tab:risk-aware-operating-points}
\begin{tabular}{crlrrrr}
\toprule
$N$ & Codebook & $\lambda$ & $D_N^{\rm rec}$ & 95\% interval & $p_{L,N}$ & 95\% interval\\
\midrule
24 & Random & .01 & .539604 & [.535977,.543232] & .372271 & [.364271,.380271]\\
24 & Random & .30 & .542583 & [.539123,.546044] & .354500 & [.346432,.362568]\\
24 & Zero path & .01 & .539812 & [.535964,.543661] & .346125 & [.338768,.353482]\\
24 & Zero path & .30 & .556854 & [.552740,.560969] & .247917 & [.240107,.255726]\\
\midrule
48 & Random & .01 & .602042 & [.599589,.604494] & .425635 & [.419995,.431276]\\
48 & Random & .30 & .603740 & [.601322,.606157] & .412385 & [.405971,.418799]\\
48 & Zero path & .01 & .601854 & [.599055,.604654] & .402073 & [.396852,.407294]\\
48 & Zero path & .30 & .635833 & [.631942,.639724] & .205010 & [.194503,.215518]\\
\midrule
96 & Random & .01 & .647125 & [.645764,.648486] & .454818 & [.450733,.458902]\\
96 & Random & .30 & .648818 & [.647352,.650283] & .443661 & [.439255,.448068]\\
96 & Zero path & .01 & .646760 & [.645384,.648137] & .427917 & [.423639,.432195]\\
96 & Zero path & .30 & .699333 & [.697097,.701570] & .115120 & [.107476,.122763]\\
\bottomrule
\end{tabular}
\end{table*}

The paired factorial interaction is defined, for either metric $Z$, by
\begin{equation}
 \begin{aligned}
 \Delta_{\rm int}(Z)
 &=\bigl(Z_{\rm zero,.30}-Z_{\rm zero,.01}\bigr)\\
 &\quad-\bigl(Z_{\rm random,.30}-Z_{\rm random,.01}\bigr).
 \end{aligned}
 \label{eq:zero-path-factorial-interaction}
\end{equation}
Table~\ref{tab:zero-path-factorial-interaction} gives the seed-paired estimates. For control risk, the negative interaction grows in magnitude from $-0.0804$ at $N=24$ to $-0.3016$ at $N=96$. For reconstruction distortion, the corresponding interaction is positive and grows from $0.0141$ to $0.0509$. All six 95\% intervals exclude zero. The factorial contrast therefore identifies a codebook--multiplier interaction, rather than attributing the entire effect to either the zero path or the risk weight alone. At $\lambda=0.01$, the zero-path codebook already reduces $p_{L,N}$ relative to the random codebook by 0.0261, 0.0236, and 0.0269 at $N=24,48,96$, respectively, while the paired distortion differences are close to zero and their 95\% intervals include zero. The stronger risk-weight setting therefore amplifies a modest control-risk benefit that is available without a measurable distortion penalty at the lower multiplier.

\begin{table*}[t]
\centering\small
\caption{Paired factorial interaction across 20 held-out seed clusters.}
\label{tab:zero-path-factorial-interaction}
\begin{tabular}{crrrr}
\toprule
$N$ & $\Delta_{\rm int}(D_N^{\rm rec})$ & 95\% interval & $\Delta_{\rm int}(p_{L,N})$ & 95\% interval\\
\midrule
24 & $+0.014063$ & [0.012476,0.015649] & $-0.080438$ & [-0.088733,-0.072142]\\
48 & $+0.032281$ & [0.030042,0.034520] & $-0.183813$ & [-0.194712,-0.172913]\\
96 & $+0.050880$ & [0.049319,0.052441] & $-0.301641$ & [-0.309216,-0.294065]\\
\bottomrule
\end{tabular}
\end{table*}

The weighted stage decomposition in Table~\ref{tab:zero-path-stage-contributions} sums each source--stage event count after normalization by the total number of source symbols in its seed and arm. The full-reception stage accounts for approximately 69--71\% of the control-risk interaction across the three block lengths. The Base-only and Base-plus-first-refinement stages account for the remainder. The Base-erasure stage contributes zero because its fallback action is the same in all four arms. The same full-reception stage accounts for approximately 73--78\% of the distortion interaction.

\begin{table}[ht]
\centering\small
\caption{Weighted factorial interaction contributions by decoder stage. Entries are mean unconditional contributions over the 20 held-out seeds.}
\label{tab:zero-path-stage-contributions}
\begin{tabular}{crrr}
\toprule
$N$ & Stage & $\Delta p_L$ contribution & $\Delta D^{\rm rec}$ contribution\\
\midrule
24 & All received & $-0.056833$ & $+0.010938$\\
24 & Base plus child & $-0.014875$ & $+0.002458$\\
24 & Base only & $-0.008729$ & $+0.000667$\\
24 & Base erased & $0$ & $0$\\
\midrule
48 & All received & $-0.127552$ & $+0.023406$\\
48 & Base plus child & $-0.033958$ & $+0.005906$\\
48 & Base only & $-0.022302$ & $+0.002969$\\
48 & Base erased & $0$ & $0$\\
\midrule
96 & All received & $-0.209396$ & $+0.037396$\\
96 & Base plus child & $-0.055047$ & $+0.009083$\\
96 & Base only & $-0.037198$ & $+0.004401$\\
96 & Base erased & $0$ & $0$\\
\bottomrule
\end{tabular}
\end{table}

The source-symbol decomposition at $N=96$ is reported in Table~\ref{tab:zero-path-source-contributions}. Each entry is an unconditional contribution, normalized by the total number of source symbols in the corresponding seed and arm. The four contributions sum to the overall interaction in Table~\ref{tab:zero-path-factorial-interaction}.

\begin{table*}[t]
\centering\small
\caption{Weighted source-symbol contributions to the factorial interaction at $N=96$. Intervals are paired 95\% $t_{19}$ intervals.}
\label{tab:zero-path-source-contributions}
\begin{tabular}{crrrr}
\toprule
Source symbol & $\Delta p_L$ contribution & 95\% interval & $\Delta D^{\rm rec}$ contribution & 95\% interval\\
\midrule
0 & $-0.107422$ & [-.110348,-.104496] & $-0.107422$ & [-.110348,-.104496]\\
1 & $-0.065672$ & [-.068034,-.063310] & $+0.053604$ & [.051794,.055414]\\
2 & $-0.064385$ & [-.066513,-.062257] & $+0.051073$ & [.049174,.052972]\\
3 & $-0.064161$ & [-.066154,-.062169] & $+0.053625$ & [.051505,.055745]\\
\bottomrule
\end{tabular}
\end{table*}

For source symbol $0$, reconstruction to zero is semantically correct and has negligible estimated control risk under the specified state and noise law. For positive source symbols, mapping to zero also has negligible estimated control risk, but is semantically incorrect. Thus, the risk reduction is not a distortion-free control gain. It exploits the mismatch between the low-risk action set and the semantically correct reconstruction.

For this initial $\lambda=0.3$ evaluation, the mean differences $p_{L,N}^{\rm layered}-p_{L,N}^{\rm flat}$ are $-0.002958$, $-0.085135$, and $-0.202266$ at $N=24,48,96$, respectively. The paired 95\% intervals are approximately $[-0.0155,0.0096]$, $[-0.0996,-0.0707]$, and $[-0.2130,-0.1916]$. At $N=24$, 17 of 20 individual seeds meet the $0.02$ tolerance. All 20 do so at $N=48$ and $N=96$. These results characterize the factorial mechanism audit and are not the final validation of the refined multiplier.

\subsubsection{Independent validation of the refined risk-constrained operating point}
\label{subsec:zero-path-independent-validation}
Table~\ref{tab:lambda-development-tradeoff} reports the paired risk comparison at $N=24$, together with the equally weighted reconstruction distortion averaged over $N\in\{24,48,96\}$. The risk differences are candidate minus flat, so negative values favor the candidate. The two candidates exhibit a clear distortion--risk tradeoff. At $N=24$, $\lambda=0.300$ has the lower mean risk difference and more seed-level passes. Across the three block lengths, however, $\lambda=0.275$ has the lower equally weighted mean reconstruction distortion. Since both candidates satisfy the prespecified risk constraints at every block length, we selected $\lambda=0.275$ by the lower three-block average distortion, not because it uniformly improves risk. This choice was fixed before examining the new held-out data.

\begin{table*}[t]
\centering\small
\caption{Development comparison of the two feasible risk-weight candidates. Risk differences are candidate minus flat at $N=24$, with paired 95\% seed-level $t_{39}$ intervals. The seed pass count is the number of development seeds with a risk difference no greater than $0.02$ at $N=24$. The final column reports the equally weighted mean reconstruction distortion across $N\in\{24,48,96\}$.}
\label{tab:lambda-development-tradeoff}
\begin{tabular}{crrrr}
\toprule
$\lambda$ & $N$ & Mean risk gap [95\% CI] & Seed pass count & Three-block mean $D^{\rm rec}$\\
\midrule
0.275 & 24 & $+0.004865$ [$-0.003002,0.012731$] & 29/40 & 0.624873\\
0.300 & 24 & $-0.005750$ [$-0.013618,0.002118$] & 36/40 & 0.630292\\
\bottomrule
\end{tabular}
\end{table*}

Table~\ref{tab:zero-path-independent-validation} reports paired seed-level means and two-sided 95\% $t_{39}$ intervals for the differences from the flat comparator. The risk constraint is assessed separately at each block length.

\begin{table*}[t]
\centering\scriptsize
\caption{Independent validation of the fixed zero-path design with $\lambda=0.275$ on 40 held-out seed clusters. Differences are zero-path minus flat and intervals are paired 95\% $t_{39}$ intervals. The final column counts seeds with a risk difference no greater than $0.02$.}
\label{tab:zero-path-independent-validation}
\resizebox{\textwidth}{!}{%
\begin{tabular}{crrrrrrr}
\toprule
$N$ & $D_N^{\rm rec}$ & $D_{N,\rm flat}^{\rm rec}$ & $\Delta D_N^{\rm rec}$ [95\% CI] & $p_{L,N}$ & $p_{L,N}^{\rm flat}$ & $\Delta p_{L,N}$ [95\% CI] & Seed pass count\\
\midrule
24 & 0.555625 & 0.567323 & $-0.011698$ [$-0.016172,-0.007224$] & 0.258740 & 0.247010 & $+0.011729$ [$0.003767,0.019691$] & 26/40\\
48 & 0.631437 & 0.624307 & $+0.007130$ [$0.004265,0.009996$] & 0.227187 & 0.286193 & $-0.059005$ [$-0.066935,-0.051075$] & 40/40\\
96 & 0.693419 & 0.660469 & $+0.032951$ [$0.030565,0.035336$] & 0.130018 & 0.317654 & $-0.187635$ [$-0.196000,-0.179271$] & 40/40\\
\bottomrule
\end{tabular}%
}
\end{table*}

All three block lengths satisfy the prespecified aggregate constraint. At $N=24$, the mean risk difference is positive and its confidence interval lies below the tolerance but above zero. Thus, the candidate is not safer than the flat comparator at this block length, although its mean excess risk remains within the allowed $0.02$. The upper confidence endpoint is $0.019691$, leaving a margin of only $0.000309$, and 26 of 40 individual seeds meet the seed-level tolerance. At $N=48$ and $N=96$, the risk differences are negative, their confidence intervals exclude zero, and all 40 seeds meet the tolerance. The reconstruction-distortion comparison changes in the same block-length-dependent way. The zero-path design has lower distortion at $N=24$, but higher distortion at $N=48$ and $N=96$. The risk reduction at the two larger block lengths is therefore accompanied by a measurable semantic-distortion cost.

The two secondary erasure scenarios provide a consistency check beyond the primary mild-progressive condition. The mean risk differences are negative at all three block lengths under both no erasures and base-loss stress. These secondary results were not used to select the multiplier or to assess the primary feasibility rule.

\subsubsection{Sensitivity to the Lyapunov-event threshold}
\label{subsec:m9-threshold-sensitivity}
The held-out comparison was re-evaluated over the prespecified event family
\begin{equation}
 E_L(a,t)=\{V(y^+)>aV(y)+t\},\qquad
 (a,t)\in\mathcal T,
 \label{eq:m9-general-event}
\end{equation}
with
\[
 \mathcal T=\{0.6,0.7,0.8,0.9\}\times
            \{0.10,0.125,0.15,0.175,0.20\}.
\]
The codebook, encoder objective, selected paths, and decoder outputs were held fixed. Only event classification was recomputed. Thus the audit tests threshold sensitivity and does not reoptimize the code for each event definition.

For the deterministic alignment argument, the four sufficient margins are
\begin{align}
 \gamma_{0\to\mathrm{ext}}(a,t)
 &=\frac12(r\sigma_0-b\rho)^2-\frac a2\rho^2-t,\\
 \gamma_{\mathrm{ext}\to\mathrm{ext}}(a,t)
 &=\frac12(r\sigma_1-b\delta)^2-\frac a2r^2-t,\\
 \gamma_H(a,t)
 &=\frac a2(r-\delta)^2+t-\frac12b^2r^2,\\
 \gamma_C(a,t)
 &=t-\frac12b^2\max\{\rho,\delta\}^2.
 \label{eq:m9-margins}
\end{align}
The strict margin test passes at 10 of the 20 grid points. This includes all five values of $t$ when $a=0.6$, the first four values when $a=0.7$, and only $t=0.10$ when $a=0.8$. No point with $a=0.9$ passes. The nominal threshold $(a,t)=(0.7,0.15)$ has minimum margin approximately $0.028254$. The deterministic certificate covers these 10 grid points. Results at the remaining grid points provide separate finite-sample evidence.

On the 40 held-out seed clusters, the candidate mean event rate ranges from $0.156465$ to $0.205315$, while the flat comparator ranges from $0.220481$ to $0.283619$. Candidate-minus-flat differences range from $-0.078304$ to $-0.064016$. A 20,000-replicate paired seed-cluster bootstrap, using the same resampled seeds across all thresholds, gives two-sided 95\% simultaneous max-$t$ intervals whose upper endpoints are all below zero. The largest upper endpoint is $-0.059653$. The one-sided simultaneous upper bounds are also all negative, with maximum $-0.060355$.

The stage decomposition shows how the event-rate difference arises. Across the grid, the exceptional-error fraction is $\eta=0.662175$ with 95\% interval $[0.656994,0.667357]$, $q_H=0$ at every grid point, and the overall coupling $q$ ranges from $0.257501$ to $0.337825$. Reconstruction distortion is unchanged by threshold reclassification. The candidate mean is $0.626827$, the flat mean is $0.617366$, and the paired difference is $0.009461$ with 95\% bootstrap interval $[0.007558,0.011398]$. The audit shows that the binary event-rate comparison is stable over the tested threshold grid, alongside a measurable distortion penalty.
\subsection{Independent mean-shift validation}
\label{subsec:continuous-cost-mean-shift-validation}

A separate validation evaluates the continuous-cost selector under
controlled shifts of the source-conditioned state means. It uses 40
independent seed/codebook clusters (seeds 280--319), block lengths
$N\in\{24,48,96\}$, the three erasure scenarios (none, mild
progressive, and base-loss stress), and $100$ blocks per condition.
The shift level is $\alpha\in\{0,0.5,1\}$. For source class $s$,
\[
Y\mid S=s\sim\operatorname{Unif}\left(
\mathbb B_3\left(c_s+\alpha r_su_s,(1-\alpha)r_s\right)
\right),
\]
where $\mathbb B_3(x,r)$ denotes the Euclidean ball in $\mathbb R^3$, and $u_s$ is the normalized direction
$B^\top(a_{j_s}-a_s)$ with $j_s$ minimizing the nominal off-diagonal
cost in row $s$. This moves the support ball toward the most adverse
mean-shift direction while reducing its radius so that the support
remains within the original ball. The selectors are Hamming, binary
risk, nominal continuous cost, shifted-mean continuous cost, and flat.
The nominal selector uses $L_{\mathrm{nom}}$ for every $\alpha$.
The shifted-mean oracle uses the cost matrix evaluated at the shifted
conditional means. All selectors share the source, state, noise, and
erasure realizations. The continuous-cost multiplier is fixed at
$\lambda_L=0.5$.

The nominal and shifted-mean selectors have very similar group means
across the tested conditions. Their largest absolute differences in
group means are $1.3021\times10^{-4}$ for reconstruction distortion,
$5.1042\times10^{-4}$ for the realized Lyapunov-event rate, and
$1.1192\times10^{-4}$ for the empirical pair score. Some paired
seed-cluster intervals still resolve small differences, while the
observed group-mean differences remain small in absolute terms. The
reconstruction-distortion and event-rate group means are unchanged
across the three shift levels, while the pair score changes only
slightly. Comparisons with flat selection vary with block length, erasure
scenario, and metric.

The event threshold $V(Y^+)>0.7V(Y)+0.15$ is separated on this
operating grid. With 200,000 independent Monte Carlo draws for each
of the 48 $(\alpha,s,j)$ combinations, the estimated event
probabilities are all zero or one, and no draw falls within
$10^{-3}$ of the threshold. The smallest observed absolute margin is
$0.0109355$. We therefore use this event as a realized event-rate
outcome in the mean-shift comparison. The probability-prediction
validation reported next concerns the continuous pair score.

\subsection{Independent pair-score prediction validation}
\label{subsec:action-risk-predictive-results}
The independent study evaluates whether the source-conditioned score computed before transmission predicts the realized one-step physical excess drift. Across all 27 combinations of block length, erasure scenario, and selector arm, the largest absolute difference between the predicted pair score and the realized pair-risk estimate is $1.78\times10^{-4}$. The corresponding largest absolute difference between predicted pair risk and realized physical excess drift is $1.77\times10^{-4}$. Table~\ref{tab:action-risk-calibration} reports pooled seed-cluster residuals. All six pooled 95\% intervals include zero. At the individual-stratum level, 4 of 27 pair-risk residual intervals and 2 of 27 physical-drift residual intervals exclude zero. The deviations remain small in absolute magnitude. These results show close one-step score predictive agreement under the prescribed source-conditioned sampling law.

\begin{table}[t]
\centering\setlength{\tabcolsep}{2.5pt}
\footnotesize
\caption{Pooled calibration residuals in the independent predictive validation. Each interval is based on 40 independent seed/codebook clusters.}
\label{tab:action-risk-calibration}
\begin{tabularx}{\columnwidth}{lXrr}
\toprule
Arm & Observed quantity & Mean residual & 95\% interval\\
\midrule
Continuous & Pair risk & $+0.000013$ & $[-0.000061,0.000086]$\\
Continuous & Physical excess drift & $+0.000014$ & $[-0.000060,0.000087]$\\
Flat & Pair risk & $-0.000034$ & $[-0.000084,0.000016]$\\
Flat & Physical excess drift & $-0.000031$ & $[-0.000082,0.000019]$\\
Hamming & Pair risk & $-0.000004$ & $[-0.000086,0.000078]$\\
Hamming & Physical excess drift & $-0.000002$ & $[-0.000084,0.000080]$\\
\bottomrule
\end{tabularx}
\end{table}

The independent validation also measures the design effect of using the continuous excess-drift score. Table~\ref{tab:action-risk-selector-validation} reports paired differences averaged over the nine block-length/scenario conditions within each seed cluster. Relative to flat coding, continuous-cost selection reduces realized pair risk by $0.023900$ and realized physical excess drift by $0.023902$, while increasing reconstruction distortion by $0.036885$. Relative to Hamming-only selection, it reduces pair risk and physical excess drift by approximately $0.037730$, with a distortion increase of $0.009390$. The 95\% cluster-level intervals exclude zero for all six comparisons.

\begin{table}[t]
\centering
\scriptsize
\caption{Independent held-out paired differences for continuous-cost selection. Differences are continuous-cost minus comparator, averaged over the nine conditions within each of 40 seed/codebook clusters.}
\label{tab:action-risk-selector-validation}
\begin{tabularx}{\columnwidth}{lXrr}
\toprule
Comparator & Metric & Mean difference & 95\% interval\\
\midrule
Flat & Reconstruction distortion & $+0.036885$ & $[0.036121,0.037649]$\\
Flat & Realized pair risk & $-0.023900$ & $[-0.025085,-0.022715]$\\
Flat & Physical excess drift & $-0.023902$ & $[-0.025087,-0.022717]$\\
\midrule
Hamming & Reconstruction distortion & $+0.009390$ & $[0.009159,0.009620]$\\
Hamming & Realized pair risk & $-0.037730$ & $[-0.038638,-0.036822]$\\
Hamming & Physical excess drift & $-0.037730$ & $[-0.038638,-0.036823]$\\
\bottomrule
\end{tabularx}
\end{table}

Against flat coding, continuous-cost selection lowers pair risk in eight of the nine conditions. The exception is mild-progressive erasure at $N=24$, where the pair-risk difference is $+0.006369$ with 95\% interval $[0.002811,0.009928]$. Against Hamming-only selection, pair risk is lower in all nine conditions, while reconstruction distortion is higher. The evidence supports a predictive finite-alphabet action-risk criterion and a condition-dependent risk--distortion tradeoff over the tested operating grid. Cumulative LQR performance and closed-loop behavior are assessed separately in the trajectory-level studies.

\section{Discussion}

\subsection{Operational significance of action-risk accounting}
The source-conditioned matrix $L_{\sigma_y}(s,j)$ retains information omitted by Hamming distortion, including the source class, the applied action, and the direction of the resulting one-step Lyapunov change. Once the codebook and packet-erasure law are fixed, its packet-weighted score can be evaluated before transmission. Across 40 independent seed/codebook clusters, the predicted pair risk closely tracks realized one-step physical excess drift under the prescribed source-conditioned state law. The conditional-mean identity also quantifies how this score changes when the state law shifts. Although the derived lower-bound matrix remains strictly positive at the tested shift radii, the selector experiments show close nominal and shifted-mean performance rather than a uniform advantage over flat selection. The criterion therefore supplies a physically interpretable path score, while its value for selection remains dependent on the operating condition and metric.

\subsection{Geometric guarantees and their domain}
The geometric results classify finite-action errors on the specified semantic regions when the strict separation inequalities hold. Their finite-horizon extension uses the two-sided margin $\eta=\min\{\mu_C,\mu_G\}$. Along an all-noise-good trajectory, a correct action sends the state into the central region, whereas an incorrect action sends it outside the region union. This yields $\mathsf A_T\iff\mathsf E_T$ and the stopped geometric and LQR-lookahead regret bounds. The semantic-distortion envelope additionally depends on the stated source law, and the symmetry bound requires a permutation-equivariant codebook ensemble with fixed-zero fallback. These are local and model-dependent guarantees, not unrestricted claims about arbitrary closed-loop trajectories.

\subsection{Evidence across operating conditions}
The matched-rate comparisons favor flat coding in reconstruction fidelity, but the control-risk ordering changes with the erasure pattern. In the closed-loop study, the layered code has higher reconstruction distortion throughout the grid. Its step-level event rate and cumulative LQR cost are lower under Base-loss stress and higher under mild progressive erasures. The fallback audit exhibits the same fidelity--control tension: both nonzero fallback rules reduce semantic distortion relative to zero fallback, but increase cumulative LQR cost and the measured control-risk quantities. Best-of-two fallback performs better than nearest-Base fallback on these control measures, although neither improves on zero fallback. For continuous-cost selection, nominal and shifted-mean selectors perform similarly at the group level, with comparisons against flat selection depending on block length, erasure scenario, and metric. These results do not support a universally preferred coding or fallback policy.

\subsection{Local guarantees and closed-loop behavior}
Proposition~\ref{prop:separation} identifies action error with failure of terminal capture when the pre-action state lies in one of the four regions, the task label matches that region, and the perturbation remains below the stated margin. Applying this identity over multiple steps requires those conditions to persist. Under the exogenous-task protocol, the disjoint closed-loop audit finds that they are rarely satisfied after initialization. States seldom remain in the certified regions, and task labels often differ from current region labels. Accordingly, the bound in \eqref{eq:offregion-noise-bound} gives little quantitative control over the complete trajectory.

The stopped-regret experiment tests the finite-horizon result separately. At the intermediate radius, the persistence identity has no disagreements on sampled all-noise-good trajectories, and each cell's stopped geometric and LQR-lookahead regret exceeds its nominal theorem bound with a positive seed-cluster bootstrap gap. The median first-exit time is one transition, limiting the practical guarantee to a short window. By contrast, the costate decomposition accounts exactly for the realized cumulative LQR difference between complete layered and flat trajectories. The three analyses thus address next-region behavior, pre-exit cost, and full-trajectory cost, respectively.

At the protocol level, the four decoder outcomes and their reception probabilities determine the design criterion. Under independent erasures, fidelity and control risk vary affinely with Base-packet loss, and Corollary~\ref{cor:erasure-conflict} gives the condition under which they move in opposite directions. Because the protocol set is finite, a weighted-sum optimizer can switch between discrete choices as the weights change. Randomization does not improve a linear scalarization. These protocol-level comparisons complement, but do not extend, the local geometric classification.

\subsection{Protocol selection across operating conditions}
The coding policy should be selected against the control objective and erasure condition of interest. The mean-shift validation retains the frozen $\lambda_L=0.5$ multiplier to isolate the effect of conditional-mean displacement. A channel-dependent multiplier is a possible extension when the erasure regime is known before selection, but its switching rule would need to be developed and evaluated on separate seed/codebook clusters. Table~\ref{tab:design-guidance} summarizes the evidence over the tested block lengths and erasure patterns.

\begin{table*}[t]
\centering\small
\caption{Decision guidance supported by the finite experimental design. The recommendations are conditional on the tested channel patterns, block lengths, and evaluation metrics.}
\label{tab:design-guidance}
\begin{tabularx}{\textwidth}{p{0.20\textwidth}p{0.25\textwidth}X}
\toprule
Operating condition & Primary objective & Evidence-based implication \\
\midrule
No erasure, $N=24,48,96$ & Minimize reconstruction distortion & The flat code has lower reconstruction distortion in the tested comparisons. For cumulative LQR cost, the layered--flat difference is inconclusive at $N=24$ and favors layered at $N=48,96$. The choice therefore depends on whether fidelity or trajectory cost is primary. \\
\addlinespace
Mild-progressive erasure, $N=24,48,96$ & Control risk and cumulative LQR cost & The flat code is preferred within this comparison. The layered code has higher reconstruction distortion, higher step-level Lyapunov-event rate, and higher cumulative LQR cost at all three block lengths. \\
\addlinespace
Base-loss stress, $N=24,48,96$ & Step-level Lyapunov risk and cumulative LQR cost & The layered code has lower step-level event rate and lower cumulative LQR cost, despite higher reconstruction distortion. Choose it only when the control metrics take priority over reconstruction fidelity. \\
\addlinespace
Fallback selection & Balance semantic distortion and control outcomes & Do not select a fallback rule from reconstruction distortion alone. The tested fallback comparisons include cases where lower semantic distortion accompanies higher LQR cost and event frequency. Evaluate the applied action and control metrics jointly. \\
\addlinespace
Continuous-cost selection & Assess robustness to conditional-mean shifts & The exact mean-shift bound preserves positive off-diagonal costs at the prescribed radii. Nominal and shifted-mean selectors have close group-level performance, while comparisons with flat selection depend on block length, erasure scenario, and metric. \\
\bottomrule
\end{tabularx}
\end{table*}

For a given operating condition, the control metric should be fixed as a constraint or primary objective before semantic distortion is optimized. If reconstruction fidelity is primary, distortion should be compared at the relevant erasure pattern and block length. If event risk or cumulative cost takes priority, candidate protocols should first be screened on those measures, with the resulting distortion penalty reported. The finite-design averages do not establish a hard risk guarantee. Such a constraint requires validation on the target operating distribution.

\subsection{Scope of the results}
The geometric and stopped-regret guarantees apply on the certified region and end at its first exit. The observed median first-exit time is one transition. The symmetry converse uses the permutation-equivariant codebook ensemble and fixed-zero fallback. The additive-noise and fixed-codebook results rely on the stated noise law and conditional independence across repeated blocks. Predictive validation covers 40 seed/codebook clusters under the prescribed source-conditioned law, while the mean-shift study covers three shift levels on a finite operating grid. Its binary event threshold is separated on that grid and therefore does not support a non-degenerate event-probability calibration assessment. Finally, matched-rate comparisons equate offered rate and expected received-bit budget, but the packet-outage distributions may differ.

\section{Conclusion}
A source-conditioned excess-drift matrix scores finite-alphabet communication paths by the expected one-step physical cost of their applied actions. The finite-blocklength analysis characterizes the fidelity--risk region under packet erasures, and independent validation across 40 seed/codebook clusters shows close agreement between predicted pair risk and realized one-step excess drift. The conditional-mean identity quantifies sensitivity to state-law shifts, while the mean-shift experiment compares nominal and shifted-mean selection.

The geometric results give finite-action separation and stopped-regret bounds within a certified region. Their practical reach is limited by the observed median first-exit time of one transition. The closed-loop experiments show that local geometric conditions need not persist along complete trajectories, while the $K$-class result confirms that semantic success alone does not determine physical risk. These findings place the action-risk criterion within its operational and geometric domain.

\appendix[Proofs of the operational bounds]
\label{app:operational-bounds}

\subsection{Additive-noise tail bound}
The deterministic separation proposition gives $p_C=D$ whenever the perturbation is zero. More generally, if $\|\xi\|_2<\varepsilon_*(B)$, the triangle inequality and the definition of $\varepsilon_*(B)$ preserve the correct-action and incorrect-action classifications. A correct-action image remains inside $\cR_0$, while an incorrect-action image remains outside it. Thus the indicators $\1\{y^+\notin\cR_0\}$ and $\1\{j\ne i\}$ can differ only on the event $\{\|\xi\|_2\geq\varepsilon_*(B)\}$. Taking expectations and using $|\mathbb E U-\mathbb E V|\leq\mathbb E|U-V|$ for indicator variables gives
\[
 |p_C-D|\leq\Pp\bigl(\|\xi\|_2\geq\varepsilon_*(B)\bigr),
\]
which is \eqref{eq:noise-bound}. For isotropic Gaussian noise in three dimensions, the norm has the Maxwell distribution, yielding \eqref{eq:maxwell-tail}.

\subsection{Finite-blocklength Fano converse}
\label{app:proof-operational-fano}

\begin{theorem}[Finite-blocklength Fano converse]
\label{thm:operational-fano}
For every length-$N$ code of the form \eqref{eq:layer-index-encoder}--\eqref{eq:operational-decoder}, define the expected received index-bit rate
\[
 R_N^{\rm rx}:=\frac1N\sum_{\ell=0}^2 b_\ell\Pr(S_\ell=0).
\]
Then
\begin{equation}
 R_N^{\rm rx}\geq 2-h_2(P_{e,N})-P_{e,N}\log_2 3,
 \qquad
 R_N\geq R_N^{\rm rx}.
 \label{eq:operational-fano-rate}
\end{equation}
The same inequalities hold with $D_N^{\rm rec}$ in place of $P_{e,N}$ when $\widehat Y^N$ is used as the estimate. The result applies to block encoders and decoders within the specified packetized model, including randomized implementations when their independent random seeds are included in the decoder side information. It requires no independence assumption on packet erasures or symbol errors and no memoryless decoding rule.
\end{theorem}

Condition on $(M,S,\mathsf C)$. Since $J_t$ is a function of these variables, the entropy chain rule and conditional Fano inequality give
\begin{align*}
 H(Y^N\mid M,S,\mathsf C)
 &\leq\sum_{t=1}^NH(Y_t\mid J_t)\\
 &\leq\sum_{t=1}^N\left[h_2(p_t)+p_t\log_2 3\right]\\
 &\leq N\left[h_2(P_{e,N})+P_{e,N}\log_2 3\right],
\end{align*}
where $p_t=\Pp(J_t\ne Y_t)$ and the last inequality follows from concavity of $h_2$. Since $H(Y^N\mid S,\mathsf C)=2N$, this implies
\[
 I(Y^N. M\mid S,\mathsf C)
 \geq N\left[2-h_2(P_{e,N})-P_{e,N}\log_2 3\right].
\]
The encoder is deterministic conditional on the public codebook, so
$H(M\mid Y^N,S,\mathsf C)=0$. Consequently,
\begin{align*}
 I(Y^N. M\mid S,\mathsf C)
 &=H(M\mid S,\mathsf C)\\
 &\leq\mathbb E\left[\sum_{\ell=0}^2(1-S_\ell)b_\ell\right]
 =N R_N^{\rm rx}.
\end{align*}
For each erasure pattern, the received-message alphabet contains at most $\sum_{\ell:S_\ell=0}b_\ell$ bits, which gives the displayed upper bound. Combining the two inequalities proves the first part of \eqref{eq:operational-fano-rate}. The second follows from $R_N^{\rm rx}\leq R_N$. Replacing $J_t$ by $\widehat Y_t$ gives the reconstruction version.

\subsection{Reproducibility of the interval certificate}
\label{app:interval-certificate}
The interval certificate for Proposition~\ref{prop:stopped-regret-parameter-box} uses an exact rational Sturm sequence and outward rational interval arithmetic for the eigenvalue-dependent spectral factors and all finite action/target combinations. Each square-root endpoint inequality is verified by exact squaring. The endpoint variation counts, eigenvalue enclosures, worst-case action pairs and region triples, and strict lower bounds are recorded in the accompanying reproducibility materials. The numerical values stated in the proposition are rounded outward or downward as appropriate. The proof uses rational interval bounds rather than floating-point point estimates.

\end{document}